\pdfoutput=1
\documentclass[final,3p,times]{elsarticle}

\makeatletter
\def\ps@pprintTitle{%
  \let\@oddhead\@empty
  \let\@evenhead\@empty
  \def\@oddfoot{}%
  \let\@evenfoot\@oddfoot
}
\makeatother

\biboptions{sort&compress}

\usepackage{amsmath,amssymb,amsthm,mathtools}
\usepackage{bm}
\usepackage{graphicx}
\usepackage{array}
\usepackage{booktabs}
\usepackage{longtable}
\usepackage{subcaption}
\usepackage{xcolor}
\usepackage{tikz}
\usepackage{siunitx}
\usepackage{algorithm}
\usepackage{algpseudocode}
\algrenewcommand\algorithmicrequire{\textbf{Input:}}
\algrenewcommand\algorithmicensure{\textbf{Output:}}
\algrenewcommand{\algorithmiccomment}[1]{\hfill#1}
\algtext*{EndIf}
\algtext*{EndFor}

\graphicspath{{figures/}}

\PassOptionsToPackage{hyphens}{url}
\usepackage[
  colorlinks=true,
  linkcolor=blue!60!black,
  citecolor=blue!60!black,
  urlcolor=blue!60!black
]{hyperref}
\usepackage[nameinlink,noabbrev]{cleveref}

\crefname{appendix}{}{}
\Crefname{appendix}{}{}
\apptocmd{\appendix}{%
  \crefalias{section}{appendix}%
  \crefalias{subsection}{appendix}%
  \numberwithin{equation}{section}%
  \numberwithin{figure}{section}%
  \numberwithin{algorithm}{section}%
}{}{}

\theoremstyle{plain}
\newtheorem{theorem}{Theorem}

\theoremstyle{definition}

\theoremstyle{remark}

\newtheorem*{remark*}{Remark}

\newcommand{\Sbb}{\mathbb{S}}
\newcommand{\ii}{\mathrm{i}}
\newcommand{\dd}{\mathrm{d}}
\newcommand{\trans}{\top}

\newcommand{\vect}[1]{\bm{#1}}
\newcommand{\uvec}[1]{\hat{\bm{#1}}}
\newcommand{\mat}[1]{\mathbf{#1}}
\makeatletter
\newcommand{\dyad}[1]{{\mathpalette\@dyad{\mathbf{#1}}}}
\newcommand{\@dyad}[2]{%
  \vbox{\offinterlineskip\ialign{%
    \hfil##\hfil\cr
    $\m@th\scriptscriptstyle\leftrightarrow$\cr
    \noalign{\kern0.08ex}%
    $\m@th#1#2$\cr
  }}%
}
\makeatother
\newcommand{\abs}[1]{\left\lvert #1 \right\rvert}
\newcommand{\norm}[1]{\left\lVert #1 \right\rVert}

\DeclareMathOperator{\ReOp}{Re}
\DeclareMathOperator{\ImOp}{Im}

\newcommand{\rvswf}[1]{\mathbf{M}_{#1}^{(1)}}
\newcommand{\ovswf}[1]{\mathbf{M}_{#1}^{(3)}}
\newcommand{\Umat}{\mat{U}}
\newcommand{\Tmat}{\mat{T}}

\newcommand{\Einc}{\vect{E}^{\text{inc}}}
\newcommand{\Esca}{\vect{E}^{\text{sca}}}

\begin{document}

\begin{frontmatter}

  \title{A high-order interface-consistent invariant imbedding \texorpdfstring{$T$}{T}-matrix method}

  \author[fudan]{Zhanyang Weng}

  \author[fudan]{Niutao Liu\corref{cor1}}
  \ead{ntliu@fudan.edu.cn}

  \author[fudan]{Ya-Qiu Jin}

  \cortext[cor1]{Corresponding author.}

  \affiliation[fudan]{%
    organization={Key Laboratory for Information Science of Electromagnetic Waves (MoE), Fudan University},
    city={Shanghai},
    postcode={200433},
    country={China}%
  }

  \begin{abstract}
    The invariant imbedding $T$-matrix method (IITM) can solve electromagnetic scattering problems for irregular and inhomogeneous dielectric targets. It is a promising full wave numerical algorithm.
    However, where a spherical integration shell intersects a physical interface, traditional IITM directly truncates the spherical harmonic expansions of discontinuous material parameters and electric fields. This truncation tends to cause a pronounced Gibbs effect, limiting the scattering amplitude to first order convergence with respect to the spherical harmonic truncation order $L$.
    To address this problem, this paper proposes the interface-consistent IITM (IC-IITM). Starting from the volume integral equation, the method uses the physical interface normal to construct two new material coupling matrices $\Umat$ that preserve the continuity of the tangential electric field and normal electric displacement across interfaces. These two formulations give the fast numerical factorization (FNF-IITM) and continuous-field reconstruction (CFR-IITM) algorithms. Combined with the boundary-conforming spherical harmonic transform (BC-SHT), the method effectively controls spherical surface integration errors across interfaces and significantly improves both the convergence order and the final scattering accuracy.
    Given the required spectral coefficients, we reduce the computational cost of both CFR material elimination and radial propagation from $O(L^6)$ to $O(L^5)$ per step without explicitly forming $\Umat$.
    On the theoretical side, five error upper bound theorems are established and formally verified in Lean~4. They cover first order convergence for traditional IITM, second order convergence with a logarithmic factor for FNF on lossless targets, convergence of order $2-\arg(\varepsilon_r)/(2\pi)$ for FNF in absorbing media, and third order convergence for CFR.
    Numerical results show that on a prolate spheroid, the proposed algorithms reduce the scattering amplitude error by roughly 3 to 5 orders of magnitude compared with traditional IITM at the same truncation order.
    Under different accuracy requirements, IC-IITM reaches the Pareto frontier between computational cost and scattering accuracy, significantly outperforming traditional IITM.
  \end{abstract}


\end{frontmatter}


\section{Introduction}
Electromagnetic scattering and absorption calculations for arbitrarily shaped nonspherical particles play a fundamental role in remote sensing retrieval and atmospheric radiative transfer \cite{sun2019,bi2014,wang2023_jgr,li2024,li2025,wang2025,martikainen2025}.
The $T$-matrix method based on vector spherical wave functions (VSWFs) relates the scattered field expansion coefficients to the incident field expansion coefficients through a matrix $\Tmat$ \cite{waterman1971,mishchenko2002}. This matrix is determined solely by the particle shape, electromagnetic parameter distribution, and incident wavenumber.
Once $\Tmat$ is obtained, the scattering amplitude matrix $\mat{S}$ for any incident direction and polarization state, as well as statistical scattering properties over multiple orientations, can be computed rapidly.
The invariant imbedding $T$-matrix method (IITM) \cite{johnson1988,bi2014,sun2019} converts the volume integral equation (VIE) in three dimensions into thin shell recursions along the radial coordinate $r$. It can naturally handle irregular and inhomogeneous dielectric targets.
To improve its computational efficiency, existing studies have reduced the number of recursion layers using the Mie solution for an inscribed sphere \cite{bi2013_eff} or the extended boundary condition method (EBCM) \cite{bi2013_comb}. Target symmetry reduces matrix sizes \cite{bi2013_eff,hu2021}, implementation optimization lowers the cost per step \cite{hu2020}, and dynamic adjustment of the truncation order with shell radius reduces the active dimension \cite{bi2013_eff,hu2023}. In addition, the spherical harmonic transform (SHT) has been introduced to accelerate spectral domain assembly of the material coupling matrix $\Umat$ \cite{weng_oe}.

However, IITM still faces two accuracy bottlenecks when high precision or large nonspherical targets are considered.
First, the permittivity jumps where a spherical integration shell intersects the target surface. When a fixed spherical quadrature grid directly samples piecewise material distributions to compute $\Umat$ on each shell, cells crossing the interface introduce noticeable integration errors.
This error decreases slowly as the angular sampling density $(N_\theta,N_\phi)$ increases. High accuracy therefore often requires large oversampling factors.
To address quadrature across interfaces, previous studies have used the geometry of target cross sections for piecewise or analytical integration \cite{bi2014,zhai2019}. Recent work has further improved quadrature accuracy by treating branch singularities near contact points \cite{wu2026}.
Second, a more fundamental bottleneck arises from the Gibbs truncation effect.
On each spherical shell, traditional IITM eliminates the local singular term of the dyadic Green's function in the radial direction and constructs an effective field.
When the physical interface normal does not align with the radial direction of the shell along the intersection curve between the spherical integration surface and the target surface, the interface conditions generally do not guarantee the continuity of this effective field across the interface. As a result, both the effective field and the permittivity generally jump along the same curve.
Direct finite spherical harmonic truncation violates the Fourier factorization rules \cite{li1996}. This causes pronounced Gibbs oscillations and a loss of coupling between modes of low and high degree.
As shown in Theorem~\ref{thm:std-iitm}, traditional IITM achieves only first order convergence for the scattering amplitude with respect to the truncation order $L$. Its error decays as $O(h)$ with $h=(L+1)^{-1}$.

To address these issues, this paper proposes the interface-consistent IITM (IC-IITM). Starting from the VIE, two new material coupling matrices $\Umat$ are constructed to preserve field continuity across interfaces.
First, this paper adopts the spherical harmonic constitutive form of the normal vector field (NVF) and fast numerical factorization (FNF) from the differential theory of nonspherical particles \cite{stout2005}. An interface normal projection tensor $\mathcal{P}$ identifies the continuous tangential electric field $(\mat{I}-\mathcal{P})\vect{E}$ and normal electric displacement $\mathcal{P}\vect{D}$, which are combined with the inverse rule of Fourier factorization \cite{li1996} to construct the FNF constitutive matrix. Eliminating the radial singular term of the VIE then maps this matrix to $\Umat$ for existing $T$-matrix radial recursions, forming the FNF-IITM algorithm.
Second, to avoid approximating a discontinuous electric field by finite truncation, this paper draws on spherical harmonic representations of continuous components and local projected field formulations \cite{stout2006,vanbeurden2017}. Specifically, $(\mat{I}-\mathcal{P})\vect{E}$ and $\mathcal{P}\vect{D}$ are combined into a continuous composite vector field. The spectral constitutive relation between $\vect{E}$ and $\vect{D}$ is derived directly and mapped to $\Umat$ through the same radial elimination. Spherical harmonic truncation in the constitutive relation then acts only on a continuous field, forming the continuous-field reconstruction (CFR-IITM) algorithm.
Both new formulations keep the subsequent $T$-matrix radial iteration algorithms unchanged.

To effectively control quadrature errors across interfaces caused by grid discretization, this paper develops a boundary-conforming spherical harmonic transform (BC-SHT). For piecewise constant permittivity on each shell, the spherical Gauss and Stokes theorems convert two dimensional surface integrals into one dimensional line integrals along the intersection curves of the sphere and the target. This gives the spherical harmonic expansion coefficients of the shell material distribution with high accuracy.
In addition, for three dimensional targets without symmetry, this paper extends the spectral domain assembly method \cite{weng_oe} to material and projection matrices containing interface normal tensors. The algorithm uses the spherical circular polarization basis, spin-weighted spherical harmonics, and generalized Gaunt coefficients. This reduces the cost of assembling the material and normal matrix entries on each shell from $O(L^6)$ for direct two dimensional angular quadrature to $O(L^5)$.
To further reduce the computational cost of CFR, this paper uses the property that multiplying a spherical harmonic by $\cos\theta$ changes its degree by at most one. This allows the full matrix $\Umat$ to be obtained by recurrence from the rows and columns of degrees $n=L$ and $n=L-1$ of the material matrices.
During radial integration, only a subset of angular degrees is normalized at each step, and the full matrix $\Tmat$ is solved once at the outer boundary. Together, these techniques reduce the per step matrix cost of both material elimination and radial propagation to $O(L^5)$.

On the theoretical side, this paper establishes five theorems that bound the errors of traditional IITM, FNF-IITM, and CFR-IITM, all formally verified in Lean~4. They establish higher order convergence upper bounds for the proposed algorithms over traditional IITM.

Numerical validation includes convergence tests on a prolate spheroid and a lossy triaxial ellipsoid with high dielectric contrast.
Results for the small prolate spheroid are compared against an independent quadruple precision EBCM reference.
For $\varepsilon_r=8$ over the final interval $L=256\to 512$, the measured convergence orders of the forward scattering amplitude are $1.0026$, $1.9232$, and $3.0038$ for traditional IITM, FNF, and CFR, respectively. At $L=512$, the proposed algorithms reduce the forward co-polarized scattering amplitude error by roughly 3 to 5 orders of magnitude compared with traditional IITM.
In the absorbing cases, the fitted convergence orders of FNF generally decrease as the material loss angle increases.
For the triaxial ellipsoid, a high order CFR solution is used as the numerical reference to compare the computational resources needed by each method to reach given relative differences.
In this case, CFR achieves a relative difference of $9.70\times 10^{-6}$ at $L=24$ with $256$ radial steps, whereas traditional IITM does not reach the $10^{-3}$ threshold within the tested range.

The remainder of this paper is organized as follows.
Section~2 reviews the $T$-matrix formulation of electromagnetic scattering, the VIE derivation of traditional IITM, and the origin of its Gibbs truncation error.
Section~3 systematically derives the FNF-IITM and CFR-IITM material coupling matrices $\Umat$ and their spectral domain assembly for three dimensional targets. It also briefly introduces the principle of BC-SHT and states the five error upper bound theorems.
Section~4 uses two numerical examples to verify the convergence orders and evaluate computational efficiency.
Section~5 discusses the results and summarizes the paper.
\ref{app:scaling}, \ref{app:bcsht}, and~\ref{app:cfr-fast} present the linearized integration and radial scaling for the matrix Riccati equation, the full derivation of BC-SHT, and the $O(L^5)$ algorithms for CFR material elimination and radial propagation, respectively.

\section{Problem formulation and IITM}
\subsection{Electromagnetic scattering problem and \texorpdfstring{$T$}{T}-matrix representation}
Consider electromagnetic scattering by a bounded target in free space at angular frequency $\omega$. The time harmonic factor $e^{-\ii\omega t}$ is assumed throughout this paper.
The scatterer occupies a bounded region $V$ enclosed by a circumscribing sphere of radius $R$ centered at the origin.
Given the scatterer and the incident electric field $\Einc$, the objective is to find the total electric field $\vect{E}$.
Outside the target, the total electric field can be decomposed as $\vect{E}=\Einc+\Esca$, where $\Esca$ is the scattered electric field. The problem therefore reduces to determining $\Esca$.

By the completeness of VSWFs, the incident electric field can be expanded in VSWFs, and the scattered electric field outside the circumscribing sphere admits a similar expansion,
\begin{subequations}
  \begin{align}
    \Einc(\vect{r}) & = \sum_{n=1}^{\infty}\sum_{m=-n}^{n}\sum_{p=1}^{2} a_{mnp} \rvswf{mnp}(\vect{r}), \\
    \Esca(\vect{r}) & = \sum_{n=1}^{\infty}\sum_{m=-n}^{n}\sum_{p=1}^{2} f_{mnp} \ovswf{mnp}(\vect{r}),\quad r>R,
  \end{align}
\end{subequations}
where $a_{mnp}$ and $f_{mnp}$ are the expansion coefficients of the incident and scattered electric fields, respectively. Here, $m$, $n$, and $p$ denote the order, degree, and mode index of a VSWF, respectively, with $n\ge 1$ and $-n\le m\le n$. The values $p=1$ and $p=2$ denote transverse electric (TE) and transverse magnetic (TM) modes, respectively.
The regular and outgoing VSWFs, $\rvswf{mnp}$ and $\ovswf{mnp}$, are defined as
\begin{subequations}
  \begin{align}
    \mathbf{M}^{(\nu)}_{mn1}(\vect{r}) & = \frac{1}{\sqrt{n(n+1)}}\nabla \times \left[ \vect{r} z^{(\nu)}_n(k_0 r) Y_{mn}(\theta,\phi) \right],\\
    \mathbf{M}^{(\nu)}_{mn2}(\vect{r})&=\frac{1}{k_0}\nabla\times \mathbf{M}^{(\nu)}_{mn1}(\vect{r}).
  \end{align}
\end{subequations}
Here, $\nu\in\{1,3\}$, $z_n^{(1)}(k_0 r)=j_n(k_0 r)$ is the spherical Bessel function of the first kind of order $n$, and $z_n^{(3)}(k_0 r)=h_n^{(1)}(k_0 r)$ is the spherical Hankel function of the first kind of order $n$.
In addition, $k_0$ is the wavenumber in free space, $(r,\theta,\phi)$ are the spherical coordinates of $\vect{r}$, and $Y_{mn}(\theta,\phi)$ is the normalized scalar spherical harmonic with the Condon--Shortley phase.

By the linearity of Maxwell's equations, $f_{mnp}$ and $a_{mnp}$ are linked by a linear mapping, namely the $T$-matrix relation
\begin{equation}
  f_{mnp} = \sum_{n'=1}^{\infty}\sum_{m'=-n'}^{n'}\sum_{p'=1}^{2} T_{mnp,m'n'p'} a_{m'n'p'},
\end{equation}
which can be written in compact matrix form as
\begin{equation}
  \mat{f} = \Tmat \mat{a},
\end{equation}
where $\mat{a}$ and $\mat{f}$ are column vectors composed of $a_{mnp}$ and $f_{mnp}$, respectively, and $\Tmat$ is the $T$-matrix of the scatterer with entries $T_{mnp,m'n'p'}$.
The $T$-matrix depends only on the target shape, electromagnetic parameter distribution, and incident wavenumber $k_0$. It is independent of the incident direction and beam profile, so once $\Tmat$ is known, the scattered field and far field scattering properties for any illumination follow directly.

The scattering amplitude matrix $\mat{S}$ describes the far field scattering properties of a target under plane wave illumination.
Consider a plane wave incident in the direction $(\theta^i,\phi^i)$, with the scattered electric field observed in the far field along $(\theta^s,\phi^s)$. In the local spherical polarization bases $(\uvec{\theta},\uvec{\phi})$ of their respective propagation directions, the scattered and incident electric fields satisfy \cite{bohren1983,mishchenko2002,weng_oe}
\begin{equation}\label{eq:scat-amp}
  \begin{bmatrix}
    E_{\theta}^{\text{sca}} \\
    E_{\phi}^{\text{sca}}
  \end{bmatrix}
  = \frac{e^{\ii k_0 r}}{-\ii k_0 r}
  \begin{bmatrix}
    S_{\theta\theta} & S_{\theta\phi} \\
    S_{\phi\theta} & S_{\phi\phi}
  \end{bmatrix}
  \begin{bmatrix}
    E_{\theta}^{\text{inc}} \\
    E_{\phi}^{\text{inc}}
  \end{bmatrix}
  = \frac{e^{\ii k_0 r}}{-\ii k_0 r}\mat{S}
  \begin{bmatrix}
    E_{\theta}^{\text{inc}} \\
    E_{\phi}^{\text{inc}}
  \end{bmatrix},\quad k_0 r\rightarrow \infty,
\end{equation}
where $E_{\theta}^{\text{inc}}, E_{\phi}^{\text{inc}}$ and $E_{\theta}^{\text{sca}}, E_{\phi}^{\text{sca}}$ are the $\uvec{\theta}$ and $\uvec{\phi}$ components of the incident plane wave and the far field scattered electric field, respectively.
From $\Tmat$ and the VSWF expansion coefficients of a plane wave, the scattering amplitude matrix can be computed directly for arbitrary incident and scattering directions \cite{mishchenko2002}.

\subsection{Traditional IITM}
Consider a bounded nonmagnetic inhomogeneous scatterer in a background with wavenumber $k_0$. Let $\varepsilon(\vect{r})$ be the permittivity relative to the background, let $\vect{D}(\vect{r})=\varepsilon(\vect{r})\vect{E}(\vect{r})$ be the electric displacement normalized by the background permittivity, and define the scattering potential $u(\vect{r})=k_0^2[\varepsilon(\vect{r})-1]$. The total electric field satisfies the VIE \cite{johnson1988,bi2013_eff,sun2019}
\begin{equation}\label{eq:vie}
  \vect{E}(\vect{r}) = \Einc(\vect{r}) + \int_{V} \dyad{G}(\vect{r},\vect{r}')\, u(\vect{r}')\vect{E}(\vect{r}')\,\dd V',
\end{equation}
where $\dyad{G}(\vect{r},\vect{r}')$ is the free space dyadic Green's function defined by
\begin{equation}
  \dyad{G}(\vect{r},\vect{r}') = \Bigl(\dyad{I} + \frac{1}{k_0^2}\nabla\nabla\Bigr)\frac{e^{\ii k_0\abs{\vect{r}-\vect{r}'}}}{4\pi\abs{\vect{r}-\vect{r}'}}.
\end{equation}
For convenience in derivation, the $3\times 3$ vector spherical harmonic (VSH) matrix is defined in the spherical unit basis $(\uvec{\theta},\uvec{\phi},\uvec{r})$ as
\begin{equation}\label{eq:vsh-mat}
  \begin{split}
    \mat{Y}_{mn}(\theta,\phi)
    &= \bigl(\mat{Y}_{mn}^{\theta},\ \mat{Y}_{mn}^{\phi},\ \mat{Y}_{mn}^{r}\bigr) \\
    &= \Biggl(-\frac{\uvec{r}\times\nabla_{\Sbb^2}Y_{mn}}{\sqrt{n(n+1)}},\ \frac{\nabla_{\Sbb^2}Y_{mn}}{\sqrt{n(n+1)}},\ Y_{mn}\uvec{r}\Biggr) \\
    &= (-1)^m\sqrt{\frac{2n+1}{4\pi n(n+1)}}\,e^{\ii m\phi}
       \begin{bmatrix}
         \ii\pi_{mn} & \tau_{mn} & 0 \\
         -\tau_{mn} & \ii\pi_{mn} & 0 \\
         0 & 0 & \sqrt{n(n+1)}\,d_{0m}^{n}(\theta)
       \end{bmatrix},
  \end{split}
\end{equation}
where $n\ge 1$, $d_{0m}^{n}(\theta)$ is the Wigner-$d$ function, $\pi_{mn}(\theta)=m\,d_{0m}^{n}(\theta)/\sin\theta$, and $\tau_{mn}(\theta)=\partial_{\theta}d_{0m}^{n}(\theta)$.
In particular, when $n=0$, only the radial term $\mat{Y}_{00}=Y_{00}\uvec{r}$ is kept.
The $3\times 2$ radial function matrices are defined as
\begin{equation}
  \begin{aligned}
    \mat{J}_n(r) &=
    \begin{bmatrix}
      j_n(k_0 r) & 0 \\
      0 & \frac{1}{k_0 r}\partial_r[r j_n(k_0 r)] \\
      0 & \sqrt{n(n+1)}\frac{j_n(k_0 r)}{k_0 r}
    \end{bmatrix}, \\
    \mat{H}_n(r) &=
    \begin{bmatrix}
      h_n^{(1)}(k_0 r) & 0 \\
      0 & \frac{1}{k_0 r}\partial_r[r h_n^{(1)}(k_0 r)] \\
      0 & \sqrt{n(n+1)}\frac{h_n^{(1)}(k_0 r)}{k_0 r}
    \end{bmatrix},
  \end{aligned}
\end{equation}
and with $\Omega=(\theta,\phi)$ denoting the spherical angular coordinates, the incident and scattered electric fields take the compact form
\begin{subequations}\label{eq:field-exp}
  \begin{align}
    \Einc(\vect{r}) &= \sum_{n=1}^{\infty}\sum_{m=-n}^{n} \mat{Y}_{mn}(\Omega)\mat{J}_n(r)\begin{pmatrix}a_{mn1}\\ a_{mn2}\end{pmatrix}, \label{eq:field-exp-inc} \\
    \Esca(\vect{r}) &= \sum_{n=1}^{\infty}\sum_{m=-n}^{n} \mat{Y}_{mn}(\Omega)\mat{H}_n(r)\begin{pmatrix}f_{mn1}\\ f_{mn2}\end{pmatrix},\quad r>R,
  \end{align}
\end{subequations}
and the dyadic Green's function is expanded in the VSH basis as \cite{johnson1988,bi2013_eff,sun2019}
\begin{equation}\label{eq:green-exp}
  \dyad{G}(\vect{r},\vect{r}') = \sum_{n=1}^{\infty}\sum_{m=-n}^{n}\mat{Y}_{mn}(\Omega)\,\mat{g}_n(r,r')\,\mat{Y}_{mn}^{\dagger}(\Omega') - \frac{\uvec{r}\uvec{r}^{\trans}}{k_0^2}\delta(\vect{r}-\vect{r}'),
\end{equation}
where the superscripts $\dagger$ and $\trans$ denote the conjugate transpose and the transpose, respectively. The radial Green's kernel matrix is defined as \cite{johnson1988,bi2013_eff,sun2019}
\begin{equation}
  \mat{g}_n(r,r') =
  \begin{cases}
    \ii k_0\,\mat{H}_n(r)\mat{J}_n^{\trans}(r'), & r > r', \\
    \dfrac{\ii k_0}{2}\bigl[\mat{H}_n(r)\mat{J}_n^{\trans}(r') + \mat{J}_n(r)\mat{H}_n^{\trans}(r')\bigr], & r = r', \\
    \ii k_0\,\mat{J}_n(r)\mat{H}_n^{\trans}(r'), & r < r'.
  \end{cases}
\end{equation}

On a spherical shell of radius $r$, the vector spherical harmonic transform (VSHT) operator \cite{varshalovich1988,swarztrauber1993} and the scattering source density vector are defined as
\begin{equation}\label{eq:sht-def}
  \mathcal{S}[\vect{E}]_{mn}(r) = \int_{\Sbb^2} \mat{Y}_{mn}^{\dagger}(\Omega)\vect{E}(r,\Omega)\,\dd\Omega, \qquad
  \vect{F}_{mn}(r) = r^2\,\mathcal{S}[u\vect{E}]_{mn}(r).
\end{equation}
For a scalar function $f(r,\Omega)$ on the shell, its SHT coefficients are also denoted by $\mathcal{S}[f]_{mn}(r)=\int_{\Sbb^2}Y_{mn}^{*}(\Omega)f(r,\Omega)\,\dd\Omega$.
Substituting Eq.~\eqref{eq:green-exp} into the VIE~\eqref{eq:vie}, expanding $\Einc$ using Eq.~\eqref{eq:field-exp-inc}, and moving the radial singular term with $\delta(\vect{r}-\vect{r}')$ to the left side give
\begin{equation}\label{eq:vie-sing}
  \begin{split}
    \mat{Z}^{-1}(\vect{r})\vect{E}(\vect{r})
    &= \sum_{m,n}\mat{Y}_{mn}(\Omega)\Biggl[\mat{J}_n(r)\begin{pmatrix}a_{mn1}\\ a_{mn2}\end{pmatrix} \\
    &\qquad + \int_0^R \mat{g}_n(r,r')\vect{F}_{mn}(r')\,\dd r'\Biggr],
  \end{split}
\end{equation}
where $\mat{Z}(\vect{r})=\bigl[\mat{I}+\frac{u(\vect{r})}{k_0^2}\uvec{r}\uvec{r}^{\trans}\bigr]^{-1}=\operatorname{diag}(1,1,\varepsilon^{-1})$ is a local diagonal tensor.
It should be noted that $\mat{Z}^{-1}(\vect{r})\vect{E}(\vect{r})=(\mat{I}-\uvec{r}\uvec{r}^{\trans})\vect{E}(\vect{r})+\uvec{r}\uvec{r}^{\trans}\vect{D}(\vect{r})$ corresponds precisely to the effective field of a spherical shell cavity introduced by Johnson \cite{johnson1988} and Bi et al.\ \cite{bi2013_eff}.
Traditional IITM multiplies both sides of Eq.~\eqref{eq:vie-sing} from the left by $\mat{Z}(\vect{r})$ in the spatial domain to solve for $\vect{E}(\vect{r})$,
\begin{equation}\label{eq:e-pointwise}
  \vect{E}(\vect{r}) = \mat{Z}(\vect{r})\sum_{m,n}\mat{Y}_{mn}(\Omega)\Biggl[\mat{J}_n(r)\begin{pmatrix}a_{mn1}\\ a_{mn2}\end{pmatrix} + \int_0^R \mat{g}_n(r,r')\vect{F}_{mn}(r')\,\dd r'\Biggr],
\end{equation}
and substitutes Eq.~\eqref{eq:e-pointwise} back into Eq.~\eqref{eq:sht-def} to obtain the radial integral equation \cite{johnson1988,bi2013_eff,doicu2019}
\begin{equation}\label{eq:phi-int}
  \vect{F}_{mn}(r) = \sum_{m',n'} \Umat_{mn,m'n'}^{\mathrm{std}}(r)\Biggl[\mat{J}_{n'}(r)\begin{pmatrix}a_{m'n'1}\\ a_{m'n'2}\end{pmatrix} + \int_0^R \mat{g}_{n'}(r,r')\vect{F}_{m'n'}(r')\,\dd r'\Biggr],
\end{equation}
where $\Umat_{mn,m'n'}^{\mathrm{std}}(r)$ is a subblock of the traditional IITM material coupling matrix. Following the supermatrix formulation of Johnson and Bi et al.\ \cite{johnson1988,bi2013_eff,bi2014}, this block is given by
\begin{equation}\label{eq:u-std}
  \begin{split}
    \Umat_{mn,m'n'}^{\mathrm{std}}(r)
    &= r^2\int_{\Sbb^2}\mat{Y}_{mn}^{\dagger}(\Omega)\,u(r,\Omega)\mat{Z}(\vect{r})\,\mat{Y}_{m'n'}(\Omega)\,\dd\Omega \\
    &= k_0^2 r^2\int_{\Sbb^2}\mat{Y}_{mn}^{\dagger}(\Omega)
       \begin{pmatrix}
         \varepsilon - 1 & 0 & 0 \\
         0 & \varepsilon - 1 & 0 \\
         0 & 0 & 1 - \varepsilon^{-1}
       \end{pmatrix}
       \mat{Y}_{m'n'}(\Omega)\,\dd\Omega.
  \end{split}
\end{equation}

\begin{figure}[!tbp]
  \centering
  \includegraphics[width=0.98\linewidth]{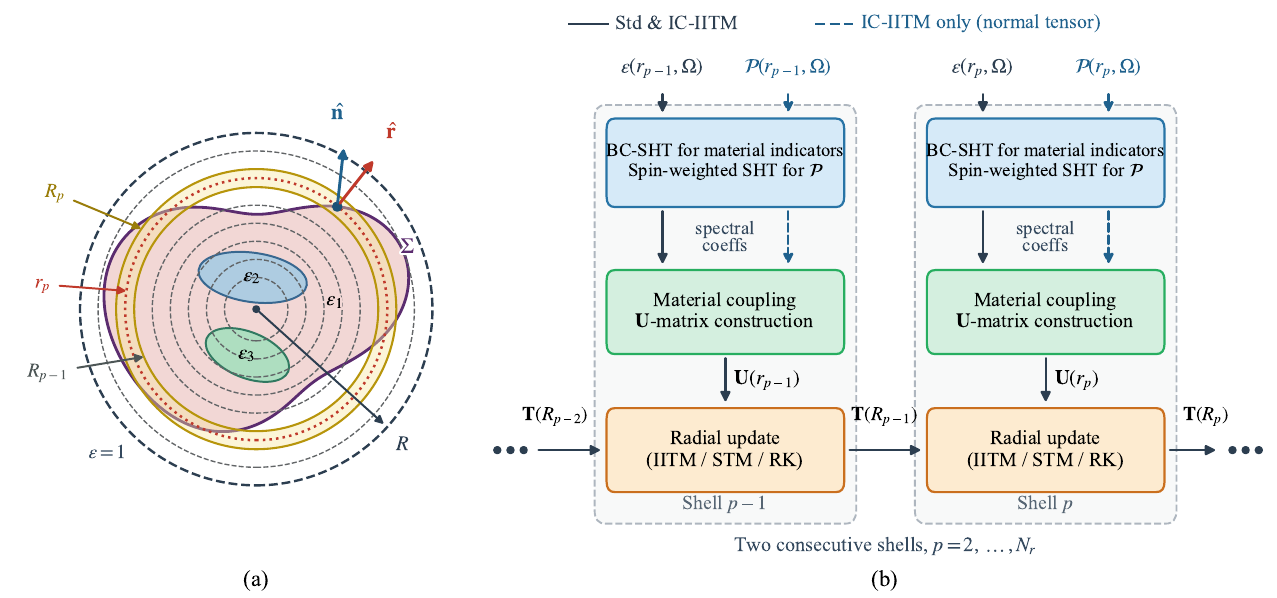}
  \caption{Schematic diagram of spherical shell discretization and radial recursion in IITM. (a) The circumscribing sphere is divided into $N_r$ concentric thin spherical shells $[R_{p-1},R_p]$, each with a representative quadrature radius $r_p$. Where a shell intersects a material interface, $\uvec{r}$ and $\uvec{n}$ denote the shell radial direction and the physical interface normal, respectively. (b) Computational workflow across two consecutive shells, where BC-SHT provides material indicator spectra and the spin-weighted SHT provides normal tensor spectra to construct the material coupling matrix $\Umat(r_p)$ before the radial update. Traditional IITM uses only the permittivity $\varepsilon$, whereas IC-IITM also introduces the normal projection tensor $\mathcal{P}$ and keeps the radial update unchanged.}
  \label{fig:iitm-schematic}
\end{figure}

For numerical computation, the spherical harmonic expansion in Eq.~\eqref{eq:phi-int} is truncated at degree $L$ ($1\le n\le L$, $-n\le m\le n$). A three dimensional problem then has $N_m=L(L+2)$ mode pairs $(m,n)$, corresponding to $2N_m=2L(L+2)$ VSWF expansion modes.
In the following, symbols with modal subscripts (such as $\Umat_{mn,m'n'}^{\mathrm{std}}, \mat{J}_n, \mat{H}_n, \mat{g}_n$) denote single modal blocks. Global matrices without modal subscripts denote finite dimensional matrices truncated to $n\le L$. These include the block diagonal matrices $\mat{J}(r),\mat{H}(r)\in\mathbb{C}^{3N_m\times 2N_m}$ and $\mat{g}(r,r')\in\mathbb{C}^{3N_m\times 3N_m}$, the global material coupling matrix $\Umat(r)\in\mathbb{C}^{3N_m\times 3N_m}$, and the $T$-matrix $\Tmat(r)\in\mathbb{C}^{2N_m\times 2N_m}$.
Accordingly, the truncated radial integral equation~\eqref{eq:phi-int} can be written compactly in matrix form as \cite{johnson1988,doicu2019}
\begin{equation}\label{eq:phi-mat}
  \vect{F}(r) = \Umat(r)\mat{J}(r)\mat{a} + \int_0^R \Umat(r)\mat{g}(r,r')\vect{F}(r')\,\dd r',
\end{equation}
where the radial Green's kernel matrix at $r'=r$ is denoted by
\begin{equation}
  \mat{g}(r) = \mat{g}(r,r) = \frac{\ii k_0}{2}\bigl[\mat{H}(r)\mat{J}^{\trans}(r) + \mat{J}(r)\mat{H}^{\trans}(r)\bigr].
\end{equation}

Next, Eq.~\eqref{eq:phi-mat} is discretized along the radial direction.
As shown in Fig.~\ref{fig:iitm-schematic}, the circumscribing sphere is divided radially into $N_r$ concentric thin spherical shells $[R_{p-1},R_p]$ ($p=1,2,\dots,N_r$, $R_{N_r}=R$). Let $r_p$ and $w_p$ denote the quadrature radius and weight of the $p$-th shell. Common radial quadrature rules include the midpoint rule, composite trapezoidal rule, and Gauss--Legendre quadrature.
An intermediate matrix is introduced as \cite{johnson1988,bi2013_eff}
\begin{equation}
  \mat{Q}(r_p) = w_p\bigl[\mat{I} - w_p\,\Umat(r_p)\mat{g}(r_p)\bigr]^{-1}\Umat(r_p),
\end{equation}
together with four block matrices \cite{johnson1988,bi2013_eff,doicu2019}
\begin{subequations}
  \begin{align}
    \mat{Q}_{11}(r_p) &= \ii k_0\,\mat{J}^{\trans}(r_p)\mat{Q}(r_p)\mat{J}(r_p), &
    \mat{Q}_{12}(r_p) &= \ii k_0\,\mat{J}^{\trans}(r_p)\mat{Q}(r_p)\mat{H}(r_p), \\
    \mat{Q}_{21}(r_p) &= \ii k_0\,\mat{H}^{\trans}(r_p)\mat{Q}(r_p)\mat{J}(r_p), &
    \mat{Q}_{22}(r_p) &= \ii k_0\,\mat{H}^{\trans}(r_p)\mat{Q}(r_p)\mat{H}(r_p).
  \end{align}
\end{subequations}
This yields the two term recurrence formula of traditional IITM \cite{johnson1988,bi2013_eff,bi2014,doicu2019},
\begin{equation}\label{eq:iitm-rec}
  \begin{split}
    \Tmat(R_p) &= \mat{Q}_{11}(r_p) + \bigl[\mat{I}+\mat{Q}_{12}(r_p)\bigr] \\
    &\quad \times \bigl[\mat{I}-\Tmat(R_{p-1})\mat{Q}_{22}(r_p)\bigr]^{-1}\Tmat(R_{p-1})\bigl[\mat{I}+\mat{Q}_{21}(r_p)\bigr].
  \end{split}
\end{equation}
Equation~\eqref{eq:iitm-rec} gives the centered recurrence scheme for the shell midpoint node $r_p=(R_{p-1}+R_p)/2$ and the forward recurrence scheme for the right endpoint $r_p=R_p$ \cite{doicu2019}.
Later, based on the superposition $T$-matrix (STM) method, Doicu and Wriedt treated the inhomogeneous sphere of radius $R_p$ as a two body scattering system formed by an inner sphere of radius $R_{p-1}$ and an outer thin shell. They derived a recurrence formula requiring only a single matrix inversion \cite{doicu2018,doicu2019},
\begin{equation}\label{eq:stm-rec}
  \begin{split}
    \Tmat(R_p) &= \Tmat(R_{p-1}) + \ii k_0\,w_p\bigl[\mat{J}^{\trans}(r_p)+\Tmat(R_{p-1})\mat{H}^{\trans}(r_p)\bigr] \\
    &\quad \times\Bigl[\mat{I} - w_p\,\Umat(r_p)\mat{g}(r_p) - \ii k_0\,w_p\,\Umat(r_p)\mat{H}(r_p)\Tmat(R_{p-1})\mat{H}^{\trans}(r_p)\Bigr]^{-1} \\
    &\quad \times \Umat(r_p)\bigl[\mat{J}(r_p)+\mat{H}(r_p)\Tmat(R_{p-1})\bigr],
  \end{split}
\end{equation}
which also yields the centered or forward scheme depending on the choice of $r_p$.
Using the matrix identity $\mat{X}(\mat{I}-\mat{Y}\mat{X})^{-1}=(\mat{I}-\mat{X}\mat{Y})^{-1}\mat{X}$, Doicu et al.\ further proved that the STM recurrence in Eq.~\eqref{eq:stm-rec} is analytically equivalent to the traditional IITM recurrence in Eq.~\eqref{eq:iitm-rec} \cite{doicu2018,doicu2019}.

In the continuous limit $N_r\to\infty$, the above recurrence schemes converge to a matrix Riccati differential equation evolving in $r$ (see Refs.~\cite{johnson1988,doicu2018,doicu2019} for detailed derivations),
\begin{equation}\label{eq:riccati-t}
  \frac{\dd\Tmat}{\dd r} = \ii k_0 \bigl(\mat{J}^{\trans} + \Tmat\mat{H}^{\trans}\bigr)\Umat(r)\bigl(\mat{J} + \mat{H}\Tmat\bigr).
\end{equation}
Both the IITM and STM recurrences above can be viewed as low order numerical discretizations of the matrix Riccati equation~\eqref{eq:riccati-t} \cite{johnson1988,doicu2019}.
To integrate Eq.~\eqref{eq:riccati-t} directly with high order ordinary differential equation solvers such as DOP853 \cite{hairer1993} or the fourth order Runge--Kutta (RK4) method, Bernoulli substitution and structure preserving linearization can be used \cite{davison1973,kenney1985,choi1990,schiff1999,doicu2019,wu2026}. Introducing auxiliary matrices $\mat{X}(r)$ and $\mat{Y}(r)$ with $\Tmat(r)=\mat{Y}(r)\mat{X}^{-1}(r)$ converts Eq.~\eqref{eq:riccati-t} into the equivalent first order linear matrix differential system,
\begin{equation}\label{eq:lifted-xy}
  \frac{\dd\mat{X}}{\dd r} = -\ii k_0\,\mat{H}^{\trans}\Umat(\mat{J}\mat{X}+\mat{H}\mat{Y}), \qquad
  \frac{\dd\mat{Y}}{\dd r} = \ii k_0\,\mat{J}^{\trans}\Umat(\mat{J}\mat{X}+\mat{H}\mat{Y}).
\end{equation}
Integrating Eq.~\eqref{eq:lifted-xy} over $[R_{p-1},R_p]$ with initial values $\mat{X}(R_{p-1})=\mat{I}$ and $\mat{Y}(R_{p-1})=\Tmat(R_{p-1})$ gives
\begin{subequations}\label{eq:lifted-int}
  \begin{align}
    \mat{X}(R_p) &= \mat{I} - \ii k_0\int_{R_{p-1}}^{R_p}\mat{H}^{\trans}(r)\Umat(r)\bigl[\mat{J}(r)\mat{X}(r)+\mat{H}(r)\mat{Y}(r)\bigr]\,\dd r, \\
    \mat{Y}(R_p) &= \Tmat(R_{p-1}) + \ii k_0\int_{R_{p-1}}^{R_p}\mat{J}^{\trans}(r)\Umat(r)\bigl[\mat{J}(r)\mat{X}(r)+\mat{H}(r)\mat{Y}(r)\bigr]\,\dd r.
  \end{align}
\end{subequations}
A single RK4 or DOP853 step advances $\mat{X}$ and $\mat{Y}$ across this interval in multiple stages. The $T$-matrix is then recovered at the right endpoint by $\Tmat(R_p)=\mat{Y}(R_p)\mat{X}^{-1}(R_p)$.
The equivalence proof between Eqs.~\eqref{eq:lifted-xy} and~\eqref{eq:riccati-t} and the single step RK4 update formulas are given in~\ref{app:scaling}.

\subsection{Error sources in IITM and the Gibbs truncation bottleneck}
At finite truncation order $L$ and radial division count $N_r$, errors in traditional IITM arise from discretizing both the radial propagation and the angular dependence on each spherical shell.
Radial discretization errors can be effectively reduced by increasing $N_r$ and using high order solvers such as RK4 or DOP853.
For radial half integer singularities caused by interface tangency points, recent work has also restored high order radial convergence through radial segmentation and a $t^2$ substitution \cite{wu2026}.
Once radial errors are well controlled, the main accuracy bottleneck of traditional IITM comes from two physically distinct angular errors on each spherical shell.

The first is the numerical quadrature error in computing shell material spectra.
The surface integral in Eq.~\eqref{eq:u-std} gives the inner product of two VSH basis matrices on the unit sphere $\Sbb^2$, weighted by the piecewise smooth material tensor $r^2 u\mat{Z}$.
When the spherical shell of radius $r$ intersects the material surface $\Sigma$, the integrand jumps along the intersection curve.
On standard latitude and longitude Gauss--Legendre quadrature grids, the quadrature error generally decays only as $O(N_\theta^{-1}+N_\phi^{-1})$ when a discontinuity curve cuts across grid cells. As a result, this quadrature error converges slowly with respect to $(N_\theta,N_\phi)$ and often requires large oversampling factors to suppress aliasing and achieve high precision \cite{weng_oe}.
Recently, Wu and Xiong significantly improved spherical quadrature accuracy for convex polyhedra and certain axisymmetric targets by combining analytical azimuthal arc integration, polar segmentation at tangency points, and square root substitutions \cite{wu2026}.
However, that approach relies on analytically locating face and edge tangency points in advance and is not general enough for smooth curved surfaces or nonconvex targets with multiple regions.

The second bottleneck is the Gibbs effect and truncation of spherical harmonic mode coupling along the intersection curve.
Even if the surface integral in Eq.~\eqref{eq:u-std} is computed to machine precision, traditional IITM is still limited by the Gibbs effect of spectral truncation.
By the orthonormality of the VSH basis, applying the VSHT to Eq.~\eqref{eq:vie-sing} gives
\begin{equation}
  \mathcal{S}[\mat{Z}^{-1}\vect{E}]_{mn}(r)
  = \mat{J}_n(r)\begin{pmatrix}a_{mn1}\\ a_{mn2}\end{pmatrix}
  + \int_0^R \mat{g}_n(r,r')\vect{F}_{mn}(r')\,\dd r'.
\end{equation}
Therefore, the untruncated Eq.~\eqref{eq:phi-int} can be written in the spectral domain as the infinite matrix product $\vect{F}=\Umat^{\infty}\mathcal{S}[\mat{Z}^{-1}\vect{E}]$.
Partitioning $\Umat^{\infty}$ into low order modes ($n\le L$) and high order modes ($n>L$) gives
\begin{equation}
  \begin{pmatrix}\vect{F}^{L} \\ \vect{F}^{H}\end{pmatrix}
  = \begin{pmatrix}\Umat^{LL} & \Umat^{LH} \\ \Umat^{HL} & \Umat^{HH}\end{pmatrix}
    \begin{pmatrix}\mathcal{S}[\mat{Z}^{-1}\vect{E}]^{L} \\ \mathcal{S}[\mat{Z}^{-1}\vect{E}]^{H}\end{pmatrix},
\end{equation}
where the upper left block $\Umat^{LL}$ is the truncated traditional material coupling matrix $\Umat^{\mathrm{std}}$. Truncating the expansion to $n\le L$ omits the high order coupling term $\Umat^{LH}\mathcal{S}[\mat{Z}^{-1}\vect{E}]^{H}$, which is precisely the local truncation error in the retained modes.
On the one hand, for a fixed output mode $(m,n)$, the jump in $u(\Omega)\mat{Z}(\Omega)$ at the intersection curve can cause the blocks $\Umat^{\infty}_{mn,m'n'}$ to decay slowly as $n'$ increases.
On the other hand, left multiplication of Eq.~\eqref{eq:vie-sing} by $\mat{Z}(\vect{r})$ is invertible before truncation, but traditional IITM inverts pointwise in space prior to truncation. Wherever the physical interface normal $\uvec{n}$ differs from the spherical integration surface normal $\uvec{r}$ along the intersection curve (see Fig.~\ref{fig:iitm-schematic}(a)), the interface conditions generally do not guarantee the continuity of $\mat{Z}^{-1}\vect{E}=(\mat{I}-\uvec{r}\uvec{r}^{\trans})\vect{E}+\uvec{r}\uvec{r}^{\trans}\vect{D}$ across the interface. This effective field therefore generally jumps as well. When it jumps across the interface, its high order spherical harmonic coefficients $\mathcal{S}[\mat{Z}^{-1}\vect{E}]^{H}$ also decay slowly.
When both $u\mat{Z}$ and $\mat{Z}^{-1}\vect{E}$ jump across the same curve, truncating the expansion of $\mat{Z}^{-1}\vect{E}$ before multiplication by the discontinuous material factor $u\mat{Z}$ violates the Fourier factorization rules. As a result, the discarded coupling term $\Umat^{LH}\mathcal{S}[\mat{Z}^{-1}\vect{E}]^{H}$ cannot be neglected and causes pronounced Gibbs oscillations \cite{li1996}. Combined with the recursive action of $\Umat^{\mathrm{std}}$ in Eq.~\eqref{eq:phi-mat}, this limits the scattering amplitude to first order $O(h)$ convergence with respect to $L$, as stated in Theorem~\ref{thm:std-iitm} of Section~\ref{subsec:theorems}.

\begin{figure}[!tbp]
  \centering
  \includegraphics[width=0.56\linewidth]{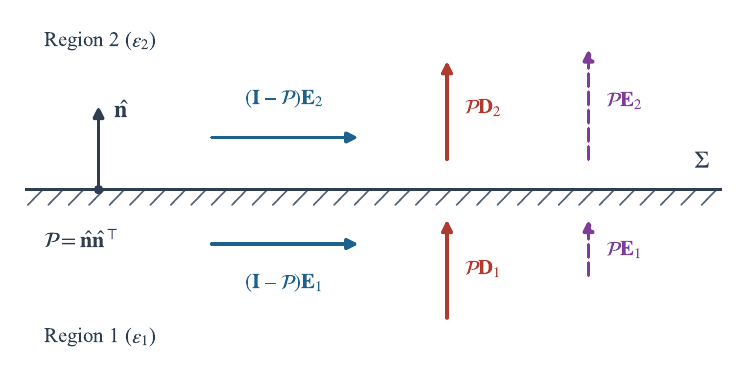}
  \caption{Schematic diagram of field jumps and normal projection at a material interface $\Sigma$. The tangential electric field $(\mat{I}-\mathcal{P})\vect{E}$ and normal electric displacement $\mathcal{P}\vect{D}$ are continuous across $\Sigma$, whereas the normal electric field $\mathcal{P}\vect{E}$ jumps across the interface.}
  \label{fig:interface-continuity}
\end{figure}

\section{IC-IITM algorithm}

\subsection{FNF-IITM and the construction of a new material coupling matrix}
At a material interface $\Sigma$, the tangential electric field and the normal electric displacement are continuous.
As shown in Fig.~\ref{fig:interface-continuity}, let $\Delta\vect{E}=\vect{E}_2-\vect{E}_1$ and $\Delta\vect{D}=\vect{D}_2-\vect{D}_1$ denote the field jumps between Region 1 and Region 2 across $\Sigma$. Along the intersection curve of the current shell with $\Sigma$, define the unit normal $\uvec{n}$ and the interface normal projector $\mathcal{P}=\uvec{n}\uvec{n}^{\trans}$. Smoothly extending this projector over the entire shell gives the normal extension tensor $\mathcal{P}$ \cite{stout2005,stout2006}, and the continuity conditions on $\Sigma$ take the form
\begin{equation}
  (\mat{I}-\mathcal{P})\Delta\vect{E} = \vect{0}, \qquad
  \mathcal{P}\Delta\vect{D} = \vect{0},
\end{equation}
and the pointwise constitutive relation $\vect{D}=\varepsilon\vect{E}$ gives $\mathcal{P}\vect{E}=\varepsilon^{-1}\mathcal{P}\vect{D}$.

Decomposing the product of the scattering potential and the electric field into tangential and normal parts gives
\begin{equation}
  u(\vect{r})\vect{E}(\vect{r}) = k_0^2\bigl[\varepsilon(\vect{r})(\mat{I}-\mathcal{P})\vect{E}(\vect{r}) + \mathcal{P}\vect{D}(\vect{r}) - \vect{E}(\vect{r})\bigr],
\end{equation}
which, when substituted into Eq.~\eqref{eq:sht-def}, splits $\vect{F}_{mn}(r)$ into a sum of three surface integrals,
\begin{equation}\label{eq:fnf-f-split}
  \begin{split}
    \vect{F}_{mn}(r) = k_0^2 r^2\Biggl[&\int_{\Sbb^2}\mat{Y}_{mn}^{\dagger}\varepsilon(\mat{I}-\mathcal{P})\vect{E}\,\dd\Omega \\
    &+ \int_{\Sbb^2}\mat{Y}_{mn}^{\dagger}\mathcal{P}\vect{D}\,\dd\Omega
    - \int_{\Sbb^2}\mat{Y}_{mn}^{\dagger}\vect{E}\,\dd\Omega\Biggr].
  \end{split}
\end{equation}
In the first term of Eq.~\eqref{eq:fnf-f-split}, the tangential electric field $(\mat{I}-\mathcal{P})\vect{E}$ is continuous across the interface. Expanding this field in the VSH basis and interchanging summation and integration give
\begin{equation}
  \begin{split}
    \int_{\Sbb^2}\mat{Y}_{mn}^{\dagger}\varepsilon(\mat{I}-\mathcal{P})\vect{E}\,\dd\Omega
    &= \sum_{m',n'}\Biggl[\int_{\Sbb^2}\mat{Y}_{mn}^{\dagger}\varepsilon\,\mat{Y}_{m'n'}\,\dd\Omega\Biggr]\mathcal{S}\bigl[(\mat{I}-\mathcal{P})\vect{E}\bigr]_{m'n'} \\
    &= \sum_{m',n'} E_{mn,m'n'}\,\mathcal{S}\bigl[(\mat{I}-\mathcal{P})\vect{E}\bigr]_{m'n'}.
  \end{split}
\end{equation}
To evaluate the second term of Eq.~\eqref{eq:fnf-f-split} involving $\mathcal{P}\vect{D}$, consider two expressions for $\mathcal{S}[\mathcal{P}\vect{E}]_{mn}$.
On the one hand, using $\mathcal{P}\vect{E}=\varepsilon^{-1}\mathcal{P}\vect{D}$ and expanding the continuous field $\mathcal{P}\vect{D}$ give
\begin{equation}
  \begin{split}
    \mathcal{S}[\mathcal{P}\vect{E}]_{mn}
    &= \int_{\Sbb^2}\mat{Y}_{mn}^{\dagger}\varepsilon^{-1}\mathcal{P}\vect{D}\,\dd\Omega \\
    &= \sum_{m',n'}\Biggl[\int_{\Sbb^2}\mat{Y}_{mn}^{\dagger}\varepsilon^{-1}\mat{Y}_{m'n'}\,\dd\Omega\Biggr]\mathcal{S}[\mathcal{P}\vect{D}]_{m'n'} \\
    &= \sum_{m',n'} F_{mn,m'n'}\,\mathcal{S}[\mathcal{P}\vect{D}]_{m'n'}.
  \end{split}
\end{equation}
On the other hand, expanding $\vect{E}$ directly and substituting it into the definition of $\mathcal{S}[\mathcal{P}\vect{E}]_{mn}$ give
\begin{equation}
  \begin{split}
    \mathcal{S}[\mathcal{P}\vect{E}]_{mn}
    &= \int_{\Sbb^2}\mat{Y}_{mn}^{\dagger}\mathcal{P}\vect{E}\,\dd\Omega \\
    &= \sum_{m',n'}\Biggl[\int_{\Sbb^2}\mat{Y}_{mn}^{\dagger}\mathcal{P}\,\mat{Y}_{m'n'}\,\dd\Omega\Biggr]\mathcal{S}[\vect{E}]_{m'n'} \\
    &= \sum_{m',n'} P_{mn,m'n'}\,\mathcal{S}[\vect{E}]_{m'n'}.
  \end{split}
\end{equation}
The three spectral material and normal matrices $E, F, P$ obtained above have $(mn,m'n')$ modal blocks\footnote{The labels $mn$ and $m'n'$ represent the composite index pairs $(m,n)$ and $(m',n')$, respectively, rather than index products.} defined as
\begin{equation}\label{eq:efp-def}
  \begin{split}
    E_{mn,m'n'} &= \int_{\Sbb^2}\mat{Y}_{mn}^{\dagger}\varepsilon\,\mat{Y}_{m'n'}\,\dd\Omega, \qquad
    F_{mn,m'n'} = \int_{\Sbb^2}\mat{Y}_{mn}^{\dagger}\varepsilon^{-1}\mat{Y}_{m'n'}\,\dd\Omega, \\
    P_{mn,m'n'} &= \int_{\Sbb^2}\mat{Y}_{mn}^{\dagger}\mathcal{P}\,\mat{Y}_{m'n'}\,\dd\Omega.
  \end{split}
\end{equation}

Take the truncation order to be $L$ and retain the radial monopole mode $\mat{Y}_{00}$ to keep the radial subspace complete. Denote the SHT and VSHT operators truncated to degree $L$ by $\mathcal{S}_L$.
The tangential subspace then has dimension $2N_m$ and the radial subspace has dimension $N_m+1$. Therefore, the material and normal matrices $E, F, P$ and the discrete constitutive matrices below all have dimension $(3N_m+1)\times(3N_m+1)$.
Because both $(\mat{I}-\mathcal{P})\vect{E}$ and $\mathcal{P}\vect{D}$ are continuous across interfaces, applying finite truncation according to the Fourier factorization rules \cite{li1996} gives $\mathcal{S}_L[\varepsilon(\mat{I}-\mathcal{P})\vect{E}]\approx E\,\mathcal{S}_L[(\mat{I}-\mathcal{P})\vect{E}]$ and $\mathcal{S}_L[\mathcal{P}\vect{E}]\approx F\,\mathcal{S}_L[\mathcal{P}\vect{D}]$.
Combining the additional approximation $\mathcal{S}_L[\mathcal{P}\vect{E}]\approx P\,\mathcal{S}_L[\vect{E}]$ with $\mathcal{S}_L[\mathcal{P}\vect{E}]\approx F\,\mathcal{S}_L[\mathcal{P}\vect{D}]$ gives $\mathcal{S}_L[\mathcal{P}\vect{D}]\approx F^{-1}P\,\mathcal{S}_L[\vect{E}]$.
Substituting these approximations into the truncated form of Eq.~\eqref{eq:fnf-f-split} yields the FNF discrete constitutive matrix $\mathcal{E}_{\mathrm{FNF}}$ in the spherical harmonic basis,
\begin{equation}\label{eq:fnf-q}
  \begin{split}
    \vect{F}(r)
    &= k_0^2 r^2\bigl\{\mathcal{S}_L[\varepsilon(\mat{I}-\mathcal{P})\vect{E}] + \mathcal{S}_L[\mathcal{P}\vect{D}] - \mathcal{S}_L[\vect{E}]\bigr\} \\
    &\approx k_0^2 r^2\bigl\{E\,\mathcal{S}_L[(\mat{I}-\mathcal{P})\vect{E}] + F^{-1}P\,\mathcal{S}_L[\vect{E}] - \mathcal{S}_L[\vect{E}]\bigr\} \\
    &= k_0^2 r^2\bigl\{E\,\mathcal{S}_L[\vect{E}] - E\,\mathcal{S}_L[\mathcal{P}\vect{E}] + F^{-1}P\,\mathcal{S}_L[\vect{E}] - \mathcal{S}_L[\vect{E}]\bigr\} \\
    &\approx k_0^2 r^2\bigl\{E\,\mathcal{S}_L[\vect{E}] - EP\,\mathcal{S}_L[\vect{E}] + F^{-1}P\,\mathcal{S}_L[\vect{E}] - \mathcal{S}_L[\vect{E}]\bigr\} \\
    &= k_0^2 r^2\bigl(\mathcal{E}_{\mathrm{FNF}} - \mat{I}\bigr)\mathcal{S}_L[\vect{E}], \qquad
    \mathcal{E}_{\mathrm{FNF}} = E(\mat{I}-P) + F^{-1}P.
  \end{split}
\end{equation}
Together with $\vect{F}(r)=k_0^2 r^2(\mathcal{S}_L[\vect{D}]-\mathcal{S}_L[\vect{E}])$, Eq.~\eqref{eq:fnf-q} defines the discrete spectral constitutive relation $\mathcal{S}_L[\vect{D}]\approx\mathcal{E}_{\mathrm{FNF}}\,\mathcal{S}_L[\vect{E}]$.

The material coupling matrix is now constructed from the discrete constitutive relation.
Traditional IITM first multiplies both sides of Eq.~\eqref{eq:vie-sing} from the left by $\mat{Z}(\vect{r})$ in the spatial domain and then truncates the expansion. Here, the truncated VSHT is applied directly to both sides of Eq.~\eqref{eq:vie-sing}.
Note that $\mat{Z}^{-1}(\vect{r})=\mat{I}+u(\vect{r})\uvec{r}\uvec{r}^{\trans}/k_0^2$. Because $\uvec{r}\uvec{r}^{\trans}$ annihilates tangential VSH components and leaves radial VSH components unchanged, $\mathcal{S}_L[\uvec{r}\uvec{r}^{\trans}\vect{E}]=\mat{R}_r\mathcal{S}_L[\vect{E}]$ holds exactly without truncation error. Here, $\mat{R}_r=\operatorname{diag}(\mat{0}_t,\mat{I}_r)$ is the global radial projection matrix partitioned into tangential and radial blocks.
Combining this with $\vect{F}(r)=r^2\mathcal{S}_L[u\vect{E}]$ gives
\begin{equation}\label{eq:vie-sing-vsht}
  \mat{J}(r)\mat{a} + \int_0^R \mat{g}(r,r')\vect{F}(r')\,\dd r'
  = \mathcal{S}_L[\vect{E}] + \frac{\mat{R}_r}{k_0^2 r^2}\vect{F}(r).
\end{equation}
Consider any discrete spectral constitutive relation $\mathcal{S}_L[\vect{D}]\approx\mathcal{E}\mathcal{S}_L[\vect{E}]$, for which $\vect{F}(r)=k_0^2 r^2(\mathcal{E}-\mat{I})\mathcal{S}_L[\vect{E}]$. Substituting this relation into Eq.~\eqref{eq:vie-sing-vsht} to eliminate $\mathcal{S}_L[\vect{E}]$ gives a unified material coupling matrix when the bracketed matrices are invertible,
\begin{equation}\label{eq:u-general}
  \begin{split}
    \Umat(r)
    &= k_0^2 r^2\bigl[\mat{I} + (\mathcal{E}-\mat{I})\mat{R}_r\bigr]^{-1}(\mathcal{E}-\mat{I}) \\
    &= k_0^2 r^2(\mathcal{E}-\mat{I})\bigl[\mat{I} + \mat{R}_r(\mathcal{E}-\mat{I})\bigr]^{-1},
  \end{split}
\end{equation}
so that the radial integral equation retains the same form as Eq.~\eqref{eq:phi-mat},
\begin{equation}\label{eq:fnf-phi-mat}
  \vect{F}(r) = \Umat(r)\Biggl[\mat{J}(r)\mat{a} + \int_0^R \mat{g}(r,r')\vect{F}(r')\,\dd r'\Biggr].
\end{equation}
Substituting $\mathcal{E}=\mathcal{E}_{\mathrm{FNF}}$ into Eq.~\eqref{eq:u-general} and partitioning into tangential and radial blocks give the FNF material coupling matrix
\begin{equation}\label{eq:u-fnf}
  \Umat^{\mathrm{FNF}}(r)
  = k_0^2 r^2
     \begin{pmatrix}
       \mathcal{E}_{tt} - \mat{I}_t - \mathcal{E}_{tr}\mathcal{E}_{rr}^{-1}\mathcal{E}_{rt} & \mathcal{E}_{tr}\mathcal{E}_{rr}^{-1} \\
       \mathcal{E}_{rr}^{-1}\mathcal{E}_{rt} & \mat{I}_r - \mathcal{E}_{rr}^{-1}
     \end{pmatrix}.
\end{equation}
Equations~\eqref{eq:u-general} and~\eqref{eq:u-fnf} clearly separate the physical roles of the two projection operators. Here, $\mathcal{P}$ encodes the continuity conditions along the intersection curve during material discretization, whereas $\mat{R}_r$ eliminates the radial singular term on the spherical shell.
It should be noted that this elimination is carried out in the complete $(3N_m+1)$ dimensional material space including $\mat{Y}_{00}$, with $\mat{J}$, $\mat{H}$, and $\mat{g}$ padded with zeros at the $(0,0)$ monopole mode.
After elimination, the $3N_m\times 3N_m$ subblock corresponding to $n\ge 1$ is passed to the radial propagation step. Thus, the radial function matrices $\mat{J}$, $\mat{H}$, and $\mat{g}$, the subsequent IITM, STM, and RK4 propagation algorithms, and the $2N_m\times 2N_m$ dimension of the $T$-matrix all remain unchanged.
Under the purely radial decomposition $\mathcal{E}_{tt}=E_{tt}$, $\mathcal{E}_{rr}=F_{rr}^{-1}$, and $\mathcal{E}_{tr}=\mathcal{E}_{rt}=\mat{0}$, Eq.~\eqref{eq:u-fnf} reduces to the traditional formula~\eqref{eq:u-std}.

\subsection{CFR-IITM algorithm}\label{subsec:cfr}
Although FNF-IITM improves convergence for lossless spheroid scattering, for the general smooth geometries in Section~\ref{subsec:theorems} the FNF error bound in lossless media still contains a $\log(1/h)$ factor (Theorem~\ref{thm:fnf-real}). In lossy media, the error bound becomes $O(h^{2-\arg(\varepsilon_r)/(2\pi)})$ and degrades as the material loss angle increases (Theorem~\ref{thm:fnf-abs}).
This error comes from approximating $-E\mathcal{S}_L[\mathcal{P}\vect{E}]$ by $-EP\mathcal{S}_L[\vect{E}]$ in Eq.~\eqref{eq:fnf-q}, even though the normal electric field $\mathcal{P}\vect{E}$ jumps across the interface.
Let $\Pi_L$ denote the spectral low pass filter that retains modes with $n\le L$. Then $\mathcal{S}_L[\mathcal{P}\vect{E}]$ can be written as
\begin{equation}
  \mathcal{S}_L[\mathcal{P}\vect{E}] = P\,\mathcal{S}_L[\vect{E}] + \mathcal{S}_L\bigl[\mathcal{P}(\mat{I}-\Pi_L)\vect{E}\bigr],
\end{equation}
where the discarded high order electric field $(\mat{I}-\Pi_L)\vect{E}$ still introduces a significant coupling error into the low order modes through $\mathcal{P}$ because $\mathcal{P}\vect{E}$ jumps across the interface.

To avoid making additional truncation approximations on discontinuous fields, this paper proposes the CFR-IITM algorithm.
This construction draws on the effective field of a spherical shell cavity \cite{johnson1988} and on related formulations using continuous components and projected fields \cite{stout2006,vanbeurden2017}. It replaces the radial projector $\uvec{r}\uvec{r}^{\trans}$ with the interface normal projector $\mathcal{P}$, introducing a composite vector field $(\mat{I}-\mathcal{P})\vect{E}+\mathcal{P}\vect{D}$ that is continuous across the interface.
When the normal extension tensor satisfies the idempotency condition $\mathcal{P}^2=\mathcal{P}$ on the current spherical shell, combining it with the pointwise constitutive relation $\vect{D}=\varepsilon\vect{E}$ allows $\vect{E}$ and $\vect{D}$ to be expressed as
\begin{subequations}
  \begin{align}
    \vect{E} &= \bigl[(\mat{I}-\mathcal{P}) + \varepsilon^{-1}\mathcal{P}\bigr]\bigl[(\mat{I}-\mathcal{P})\vect{E} + \mathcal{P}\vect{D}\bigr], \\
    \vect{D} &= \bigl[\varepsilon(\mat{I}-\mathcal{P}) + \mathcal{P}\bigr]\bigl[(\mat{I}-\mathcal{P})\vect{E} + \mathcal{P}\vect{D}\bigr].
  \end{align}
\end{subequations}
Applying the VSHT to both equations, expanding the continuous field $(\mat{I}-\mathcal{P})\vect{E}+\mathcal{P}\vect{D}$ in the VSH basis inside each integral, and interchanging summation and integration give
\begin{subequations}
  \begin{align}
    \mathcal{S}[\vect{E}]_{mn}
    &= \int_{\Sbb^2}\mat{Y}_{mn}^{\dagger}\bigl(\mat{I}-\mathcal{P}+\varepsilon^{-1}\mathcal{P}\bigr)\bigl[(\mat{I}-\mathcal{P})\vect{E}+\mathcal{P}\vect{D}\bigr]\,\dd\Omega \nonumber \\
    &= \sum_{m',n'}\Biggl[\int_{\Sbb^2}\mat{Y}_{mn}^{\dagger}\bigl(\mat{I}-\mathcal{P}+\varepsilon^{-1}\mathcal{P}\bigr)\mat{Y}_{m'n'}\,\dd\Omega\Biggr]\mathcal{S}\bigl[(\mat{I}-\mathcal{P})\vect{E}+\mathcal{P}\vect{D}\bigr]_{m'n'} \nonumber \\
    &= \sum_{m',n'}\mat{A}_{mn,m'n'}\,\mathcal{S}\bigl[(\mat{I}-\mathcal{P})\vect{E}+\mathcal{P}\vect{D}\bigr]_{m'n'}, \\
    \mathcal{S}[\vect{D}]_{mn}
    &= \int_{\Sbb^2}\mat{Y}_{mn}^{\dagger}\bigl(\varepsilon(\mat{I}-\mathcal{P})+\mathcal{P}\bigr)\bigl[(\mat{I}-\mathcal{P})\vect{E}+\mathcal{P}\vect{D}\bigr]\,\dd\Omega \nonumber \\
    &= \sum_{m',n'}\Biggl[\int_{\Sbb^2}\mat{Y}_{mn}^{\dagger}\bigl(\varepsilon(\mat{I}-\mathcal{P})+\mathcal{P}\bigr)\mat{Y}_{m'n'}\,\dd\Omega\Biggr]\mathcal{S}\bigl[(\mat{I}-\mathcal{P})\vect{E}+\mathcal{P}\vect{D}\bigr]_{m'n'} \nonumber \\
    &= \sum_{m',n'}\mat{B}_{mn,m'n'}\,\mathcal{S}\bigl[(\mat{I}-\mathcal{P})\vect{E}+\mathcal{P}\vect{D}\bigr]_{m'n'}.
  \end{align}
\end{subequations}
For $n,n'\le L$, this defines the spectral reconstruction matrices $\mat{A},\mat{B}\in\mathbb{C}^{(3N_m+1)\times(3N_m+1)}$, whose $(mn,m'n')$ modal blocks are
\begin{subequations}\label{eq:cfr-ab}
  \begin{align}
    \mat{A}_{mn,m'n'} &= \int_{\Sbb^2}\mat{Y}_{mn}^{\dagger}\bigl(\mat{I}-\mathcal{P}+\varepsilon^{-1}\mathcal{P}\bigr)\mat{Y}_{m'n'}\,\dd\Omega, \\
    \mat{B}_{mn,m'n'} &= \int_{\Sbb^2}\mat{Y}_{mn}^{\dagger}\bigl(\varepsilon(\mat{I}-\mathcal{P})+\mathcal{P}\bigr)\mat{Y}_{m'n'}\,\dd\Omega.
  \end{align}
\end{subequations}
Truncating the summations to $n,n'\le L$ and neglecting the high order tail of the continuous composite field give the truncated relations
\begin{equation}
  \mathcal{S}_L[\vect{E}] \approx \mat{A}\,\mathcal{S}_L\bigl[(\mat{I}-\mathcal{P})\vect{E} + \mathcal{P}\vect{D}\bigr], \qquad
  \mathcal{S}_L[\vect{D}] \approx \mat{B}\,\mathcal{S}_L\bigl[(\mat{I}-\mathcal{P})\vect{E} + \mathcal{P}\vect{D}\bigr].
\end{equation}
Eliminating the common spherical harmonic coefficients of the continuous field gives the CFR discrete constitutive relation and constitutive matrix $\mathcal{E}_{\mathrm{CFR}}$,
\begin{equation}\label{eq:cfr-eps}
  \mathcal{S}_L[\vect{D}] \approx \mathcal{E}_{\mathrm{CFR}}\,\mathcal{S}_L[\vect{E}], \qquad
  \mathcal{E}_{\mathrm{CFR}} = \mat{B}\mat{A}^{-1}.
\end{equation}
Substituting $\mathcal{E}=\mathcal{E}_{\mathrm{CFR}}$ into the unified radial elimination formula~\eqref{eq:u-general} gives the CFR material coupling matrix
\begin{equation}\label{eq:u-cfr}
  \Umat^{\mathrm{CFR}}(r) = k_0^2 r^2(\mat{B}-\mat{A})\bigl[\mat{A} + \mat{R}_r(\mat{B}-\mat{A})\bigr]^{-1},
\end{equation}
where $\mat{A}+\mat{R}_r(\mat{B}-\mat{A})$ takes its radial rows from $\mat{B}$ and its tangential rows from $\mat{A}$. Thus, $\Umat^{\mathrm{CFR}}(r)$ requires only a single linear solve.
In CFR, spherical harmonic truncation in the constitutive relation discards only the high order tail $(\mat{I}-\Pi_L)[(\mat{I}-\mathcal{P})\vect{E}+\mathcal{P}\vect{D}]$ of the continuous composite field, avoiding the additional FNF approximation on $\mathcal{S}_L[\mathcal{P}\vect{E}]$.
As with the FNF formulation, Eq.~\eqref{eq:u-cfr} can be passed directly into existing $T$-matrix radial iteration algorithms for each propagation step.
\ref{app:cfr-mat} gives an $O(L^5)$ fast algorithm for Eq.~\eqref{eq:u-cfr}. It first computes the columns corresponding to $n=L$ and then recurses from high to low degree to recover the full matrix $\Umat$.

Both FNF and CFR rely on a normal extension tensor $\mathcal{P}(\vect{r})$ defined smoothly over the entire spherical shell and satisfying $\mathcal{P}=\uvec{n}\uvec{n}^{\trans}$ on $\Sigma$.
For general smooth closed surfaces, a closest point normal extension can be used in a neighborhood of $\Sigma$. It smoothly extends the interface normal projector along the surface normal while preserving idempotency $\mathcal{P}^2=\mathcal{P}$, and then transitions smoothly through a cutoff function into the interior of the circumscribing sphere.
For real analytic star shaped bodies such as ellipsoids, a concentric extension $\mathcal{P}_0(\Omega)$ can also be adopted. Along each angular direction $\Omega$, it keeps the normal projector at the interface intersection unchanged. As a result, $\mathcal{P}_0(\Omega)$ is independent of the shell radius $r$, and all shells intersecting the interface can share the same normal spectral coefficients.
For CFR, $\mathcal{P}(\vect{r})$ must be a smooth symmetric tensor with eigenvalues in $[0,1]$ throughout the circumscribing sphere, and it must equal $\uvec{n}\uvec{n}^{\trans}$ on $\Sigma$. For FNF, $\mathcal{P}(\vect{r})$ must additionally satisfy $\mathcal{P}^2=\mathcal{P}$ in a neighborhood of $\Sigma$.
It should be noted that $\mathcal{P}(\vect{r})$ may have eigenvalues in $[0,1]$ without being idempotent in the smooth cutoff transition zone away from $\Sigma$. As long as $\mathcal{P}=\uvec{n}\uvec{n}^{\trans}$ holds on $\Sigma$, replacing $(\mat{I}-\mathcal{P})\vect{E}+\mathcal{P}\vect{D}$ with $(\mat{I}-\mathcal{P}+\varepsilon^{-1}\mathcal{P})^{-1}\vect{E}$ still reduces to the same continuous field on $\Sigma$. In addition, Eqs.~\eqref{eq:cfr-ab} and~\eqref{eq:u-cfr} remain completely unchanged.

\subsection{Spectral domain matrix assembly and complexity analysis for three dimensional targets}
For three dimensional targets without symmetry, efficient assembly of $E, F, P$ in Eq.~\eqref{eq:efp-def} and $\mat{A}, \mat{B}$ in Eq.~\eqref{eq:cfr-ab} is key to improving the efficiency of IC-IITM.
With spin indices $s,s'\in\{+1,-1,0\}$, a circular polarization basis $\uvec{e}_s$ is introduced on the spherical tangent plane and along the radial direction. Abbreviating $\pm 1$ as $\pm$ in component subscripts gives
\begin{equation}
  \uvec{e}_+ = \frac{\uvec{\theta}-\ii\uvec{\phi}}{\sqrt{2}}, \qquad
  \uvec{e}_- = \frac{\uvec{\theta}+\ii\uvec{\phi}}{\sqrt{2}}, \qquad
  \uvec{e}_0 = \uvec{r}.
\end{equation}
Spin-weighted spherical harmonics ${}_{s}Y_{mn}$ satisfying $\abs{s}\le n$ are introduced, with ${}_{0}Y_{mn}=Y_{mn}$.
Using their raising and lowering relations \cite{newman1966,goldberg1967}, the three columns of $\mat{Y}_{mn}$ in Eq.~\eqref{eq:vsh-mat} for $n\ge 1$ can be written concisely as
\begin{subequations}
  \begin{align}
    \mat{Y}_{mn}^{\theta} &= \frac{\ii}{\sqrt{2}}\bigl({}_{+1}Y_{mn}\uvec{e}_+ + {}_{-1}Y_{mn}\uvec{e}_-\bigr), \\
    \mat{Y}_{mn}^{\phi} &= \frac{1}{\sqrt{2}}\bigl(-{}_{+1}Y_{mn}\uvec{e}_+ + {}_{-1}Y_{mn}\uvec{e}_-\bigr), \qquad
    \mat{Y}_{mn}^{r} = Y_{mn}\uvec{e}_0.
  \end{align}
\end{subequations}
In the $(\uvec{e}_+,\uvec{e}_-,\uvec{e}_0)$ basis, $\mat{Y}_{mn}$ can therefore be written as
\begin{equation}
  \mat{Y}_{mn} = \begin{pmatrix}\uvec{e}_+ & \uvec{e}_- & \uvec{e}_0\end{pmatrix}\operatorname{diag}\bigl({}_{+1}Y_{mn},\,{}_{-1}Y_{mn},\,Y_{mn}\bigr)\mat{C},
\end{equation}
where the unitary matrix $\mat{C}$ is
\begin{equation}
  \mat{C} = \frac{1}{\sqrt{2}}
  \begin{pmatrix}
    \ii & -1 & 0 \\
    \ii & 1 & 0 \\
    0 & 0 & \sqrt{2}
  \end{pmatrix}.
\end{equation}

For a scalar function $f$, setting $f=\chi=\varepsilon-1$ and $f=\chi_0=1-\varepsilon^{-1}$ constructs $E-\mat{I}$ and $\mat{I}-F$, respectively.
Their spherical surface integrals decouple directly into three spin channels $s=+1,-1,0$ in the circular polarization basis,
\begin{equation}\label{eq:scalar-gaunt-block}
  \int_{\Sbb^2}\mat{Y}_{mn}^{\dagger} f\,\mat{Y}_{m'n'}\,\dd\Omega
  = \mat{C}^{\dagger}\operatorname{diag}\bigl(\mathcal{M}_{+1}[f],\mathcal{M}_{-1}[f],\mathcal{M}_{0}[f]\bigr)_{mn,m'n'}\mat{C},
\end{equation}
where $\mathcal{M}_s[f]_{mn,m'n'}=\int_{\Sbb^2}{}_{s}Y_{mn}^{*}\,f\cdot{}_{s}Y_{m'n'}\,\dd\Omega$.
Expand $f$ in scalar spherical harmonics as $f=\sum_{l,k}\hat{f}_{kl}Y_{kl}$ with $\hat{f}_{kl}=\mathcal{S}[f]_{kl}$. By the Wigner-3j selection rules $k=m-m'$ and $\abs{n-n'}\le l\le n+n'$ \cite{varshalovich1988}, each integral reduces to a single Gaunt summation over $l$ \cite{weng_oe},
\begin{equation}\label{eq:scalar-gaunt-sum}
  \mathcal{M}_s[f]_{mn,m'n'} = \sum_{l=\max(\abs{n-n'},\abs{k})}^{n+n'} \hat{f}_{kl}\,\mathcal{G}_{mn,m'n';kl}^{ss}, \qquad k = m - m'.
\end{equation}
Here, the generalized Gaunt coefficient $\mathcal{G}_{mn,m'n';kl}^{ss'}$ is defined as the spherical integral of the product of three spin-weighted spherical harmonics, and Eq.~\eqref{eq:scalar-gaunt-sum} corresponds to the equal spin case $s'=s$.
For spin indices $s,s'\in\{+1,-1,0\}$, this coefficient can be expressed using Wigner-3j symbols or Clebsch--Gordan coefficients \cite{varshalovich1988,beyer2014,weng_oe},
\begin{equation}\label{eq:gen-gaunt}
  \begin{split}
    \mathcal{G}_{mn,m'n';kl}^{ss'}
    &= \int_{\Sbb^2}{}_{s}Y_{mn}^{*}\cdot{}_{s-s'}Y_{kl}\cdot{}_{s'}Y_{m'n'}\,\dd\Omega \\
    &= (-1)^{m+s}\sqrt{\frac{(2n+1)(2l+1)(2n'+1)}{4\pi}} \\
    &\qquad \times
       \begin{pmatrix} n & l & n' \\ s & s'-s & -s' \end{pmatrix}
       \begin{pmatrix} n & l & n' \\ -m & k & m' \end{pmatrix} \\
    &= (-1)^{m'-s'}\sqrt{\frac{(2n+1)(2n'+1)}{4\pi(2l+1)}}\,
       C_{s,n,-s',n'}^{l}\,C_{-m,n,m',n'}^{l},
  \end{split}
\end{equation}
where $C_{m_1,n_1,m_2,n_2}^{l}$ is shorthand for the Clebsch--Gordan coefficient $C(m_1,n_1;\allowbreak m_2,n_2;\allowbreak m_1+m_2,l)$.
According to Eq.~\eqref{eq:scalar-gaunt-block}, the tangential $2\times 2$ subblock depends only on the half sum $(\mathcal{M}_{+1}+\mathcal{M}_{-1})/2$ and the half difference $(\mathcal{M}_{+1}-\mathcal{M}_{-1})/2$.
By the parity reflection properties of Wigner-3j symbols \cite{varshalovich1988}, the equal spin generalized Gaunt coefficients satisfy
\begin{equation}\label{eq:gaunt-sym}
  \begin{split}
    \mathcal{G}_{mn,m'n';kl}^{-1,-1} &= (-1)^{n+l+n'}\mathcal{G}_{mn,m'n';kl}^{+1,+1}, \\
    \mathcal{G}_{mn,m'n';kl}^{0,0} &= (-1)^{n+l+n'}\mathcal{G}_{mn,m'n';kl}^{0,0}.
  \end{split}
\end{equation}
By Eq.~\eqref{eq:gaunt-sym}, each summation below retains only terms for which $n+l+n'$ has a fixed parity, so $l$ advances with step size $2$ \cite{weng_oe},
\begin{subequations}
  \begin{align}
    \frac{\mathcal{M}_{+1}[f]_{mn,m'n'} + \mathcal{M}_{-1}[f]_{mn,m'n'}}{2}
    &= \sum_{l=\abs{n-n'},\,2}^{n+n'} \hat{f}_{kl}\,\mathcal{G}_{mn,m'n';kl}^{+1,+1}, \\
    \frac{\mathcal{M}_{+1}[f]_{mn,m'n'} - \mathcal{M}_{-1}[f]_{mn,m'n'}}{2}
    &= \sum_{l=\abs{n-n'}+1,\,2}^{n+n'-1} \hat{f}_{kl}\,\mathcal{G}_{mn,m'n';kl}^{+1,+1}, \\
    \mathcal{M}_{0}[f]_{mn,m'n'}
    &= \sum_{l=\abs{n-n'},\,2}^{n+n'} \hat{f}_{kl}\,\mathcal{G}_{mn,m'n';kl}^{0,0},
  \end{align}
\end{subequations}
where $k=m-m'$, and terms with $l<\abs{k}$ vanish.

Substituting $\chi=\varepsilon-1$ and $\chi_0=1-\varepsilon^{-1}$ into Eq.~\eqref{eq:cfr-ab} gives $\mat{I}-\mathcal{P}+\varepsilon^{-1}\mathcal{P}=\mat{I}-\chi_0\mathcal{P}$ and $\varepsilon(\mat{I}-\mathcal{P})+\mathcal{P}=\varepsilon\mat{I}-\chi\mathcal{P}$.
Computing $P$, $\mat{A}$, and $\mat{B}$ therefore reduces to evaluating the VSH projection matrices of $\mathcal{P}$ and its weighted forms $\chi_0\mathcal{P}$ and $\chi\mathcal{P}$, where different spin channels couple.
Let $p_{ss'}=\uvec{e}_s^{\dagger}\mathcal{P}\uvec{e}_{s'}$. Because $\mathcal{P}$ is a real symmetric tensor, $(p_{ss'})$ has only $4$ independent components,
\begin{equation}
  \begin{split}
    p_{++} &= \frac{\mathcal{P}_{\theta\theta}+\mathcal{P}_{\phi\phi}}{2}, \qquad
    p_{00} = \mathcal{P}_{rr}, \\
    p_{+0} &= \frac{\mathcal{P}_{\theta r}+\ii\mathcal{P}_{\phi r}}{\sqrt{2}}, \qquad
    p_{+-} = \frac{\mathcal{P}_{\theta\theta}-\mathcal{P}_{\phi\phi}+2\ii\mathcal{P}_{\theta\phi}}{2}.
  \end{split}
\end{equation}
In the integral $\int_{\Sbb^2}{}_{s}Y_{mn}^{*}\,p_{ss'}\,{}_{s'}Y_{m'n'}\,\dd\Omega$, ${}_{s}Y_{mn}^{*}$ and ${}_{s'}Y_{m'n'}$ carry spin weights $-s$ and $s'$, respectively, whereas $p_{ss'}$ carries spin weight $s-s'\in\{0,\pm 1,\pm 2\}$.
Therefore, $p_{ss'}$ is expanded in the spherical harmonic basis of the same spin weight as
\begin{equation}\label{eq:p-swsh-exp}
  p_{ss'} = \sum_{l=\abs{s-s'}}^{\infty}\sum_{k=-l}^{l}\hat{p}_{kl}^{ss'}\,{}_{s-s'}Y_{kl}, \qquad
  \hat{p}_{kl}^{ss'} = \int_{\Sbb^2}{}_{s-s'}Y_{kl}^{*}\,p_{ss'}\,\dd\Omega,
\end{equation}
so that the product of the three spherical harmonics has zero total spin weight. In the circular polarization basis, Eq.~\eqref{eq:gen-gaunt} gives a closed form for each term in the Gaunt sum, and transforming back to the original basis yields the modal blocks for $n,n'\ge 1$,
\begin{subequations}\label{eq:p-gaunt-block}
  \begin{align}
    \widetilde{P}_{mn,m'n'}^{ss'} &= \sum_{l=\max(\abs{n-n'},\abs{k},\abs{s-s'})}^{n+n'} \hat{p}_{kl}^{ss'}\,\mathcal{G}_{mn,m'n';kl}^{ss'}, \label{eq:p-gaunt-sum} \\
    P_{mn,m'n'} &= \mat{C}^{\dagger}\widetilde{P}_{mn,m'n'}\mat{C},
  \end{align}
\end{subequations}
where $k=m-m'$, and the lower summation limit follows from the selection rules of the Wigner-3j symbols in Eq.~\eqref{eq:gen-gaunt}.
When either side is the $(0,0)$ mode, $\mat{Y}_{00}=Y_{00}\uvec{e}_0$ contains only the $s=0$ radial component. That side retains only the $s=0$ radial row or column, and its basis transformation reduces to the scalar $1$, giving
\begin{subequations}
  \begin{align}
    P_{00,m'n'} &= \begin{pmatrix} \widetilde{P}_{00,m'n'}^{0,+} & \widetilde{P}_{00,m'n'}^{0,-} & \widetilde{P}_{00,m'n'}^{0,0} \end{pmatrix}\mat{C}, \\
    P_{mn,00} &= \mat{C}^{\dagger}\begin{pmatrix} \widetilde{P}_{mn,00}^{+,0} & \widetilde{P}_{mn,00}^{-,0} & \widetilde{P}_{mn,00}^{0,0} \end{pmatrix}^{\trans}, \\
    P_{00,00} &= \widetilde{P}_{00,00}^{0,0},
  \end{align}
\end{subequations}
where each entry is still given by Eq.~\eqref{eq:p-gaunt-sum}, providing a unified treatment for $P_{00,m'n'}$, $P_{mn,00}$, and $P_{00,00}$.

Constructing $\mat{A}$ and $\mat{B}$ requires the spin-weighted spherical harmonic spectra of the piecewise smooth tensor field $\mathbf{1}_D\mathcal{P}$ up to degree $2L$, where $\mathbf{1}_D$ is the indicator function of the material region $D(r)$ on the shell.
To avoid aliasing errors common in spherical quadrature, this paper adopts a dealiased pseudospectral construction \cite{orszag1970}.
Given a relative truncation tolerance $\tau>0$, an effective bandwidth $K$ is selected adaptively. Truncating the expansion of the smooth tensor field $\mathcal{P}$ in Eq.~\eqref{eq:p-swsh-exp} at degree $K$ gives a band limited tensor field $\mathcal{P}_K$ whose components satisfy
\begin{equation}
  p_{ss',K} = \sum_{l=\abs{s-s'}}^{K}\sum_{k=-l}^{l}\hat{p}_{kl}^{ss'}\,{}_{s-s'}Y_{kl}, \qquad
  \frac{\sum_{s,s'}\int_{\Sbb^2}\abs{p_{ss'}-p_{ss',K}}^2\,\dd\Omega}{\sum_{s,s'}\int_{\Sbb^2}\abs{p_{ss'}}^2\,\dd\Omega} \le \tau^2.
\end{equation}
By the triangle selection rule for spherical spectral products, the spin-weighted spherical harmonic spectrum of $\mathbf{1}_D\mathcal{P}_K$ up to degree $2L$ depends only on the expansion of $\mathbf{1}_D$ truncated to degree $B=2L+K$ \cite{varshalovich1988}.
This truncated indicator function is multiplied by $\mathcal{P}_K$ and integrated against spin-weighted spherical harmonics of degree at most $2L$. In the resulting integrand, the three factors have zero total spin weight and total degree at most $B+K+2L=2B$.
Taking $N_{\phi}\ge 2B+1$ uniform nodes in the azimuthal direction isolates the zero azimuthal mode exactly by complex exponential orthogonality. The remaining integrand is a polynomial in $\cos\theta$ of degree at most $2B$, so $N_{\theta}\ge B+1$ Gauss--Legendre nodes in the polar direction form a dealiased quadrature grid \cite{atkinson1982,atkinson2012}.
In implementation, BC-SHT (Section~3.4) computes the spherical harmonic spectrum of $\mathbf{1}_D$ up to degree $B$. Inverse transforms evaluate the truncated indicator function and $\mathcal{P}_K$ on the grid, and their pointwise product is transformed back using efficient scalar and spin-weighted SHT algorithms \cite{schaeffer2013,beyer2014}. The generalized Gaunt sums in Eq.~\eqref{eq:p-gaunt-block} then assemble $\mat{A}$ and $\mat{B}$.

In terms of computational complexity, truncating field modes at order $L$ requires material and normal spectra only up to degree $2L$. There are $O(L^2)$ input modes and $O(L^2)$ output modes, giving $O(L^4)$ mode pairs in total.
Direct quadrature over both angles requires $O(L^2)$ nodes per mode pair and costs $O(L^6)$ per shell.
In the generalized Gaunt summation above, $k=m-m'$ is fixed for each mode pair, so only $O(L)$ terms in $l$ are summed. This reduces the cost of assembling the material and normal matrix entries per shell from $O(L^6)$ for direct two dimensional angular quadrature to $O(L^5)$ \cite{weng_oe}.
Once the required spectral coefficients are given, both the material elimination in~\ref{app:cfr-mat} and the radial propagation in~\ref{app:cfr-rk4} require only $O(L^5)$ operations per step.
Including the cost of solving for the full $\Tmat$ at the outer boundary, the total matrix operation count over $N_r$ steps decreases from $O(N_r L^6)$ to $O(N_r L^5 + L^6)$, with $O(L^4)$ working memory.

\subsection{BC-SHT}
\begin{figure}[!htbp]
  \centering
  \includegraphics[width=0.96\linewidth]{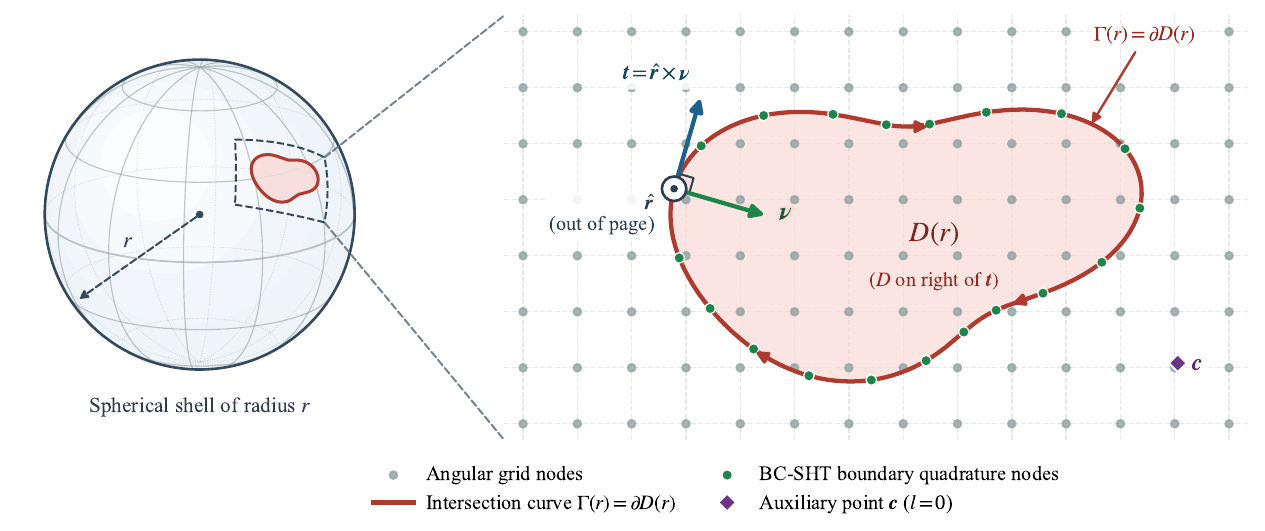}
  \caption{Geometry and local two dimensional schematic of BC-SHT on a spherical shell of radius $r$. The left panel shows where the shell of radius $r$ intersects the target interface, and the dashed outline marks the region enlarged on the right. The right panel shows the corresponding local two dimensional view. The shaded region is the spherical cross section $D(r)$, the red closed curve is the intersection curve $\Gamma(r)=\partial D(r)$, and the green dots are boundary quadrature nodes placed along $\Gamma(r)$. Along $\Gamma(r)$, $\uvec{r}$ is the outward radial unit normal, $\vect{\nu}$ is the inward unit conormal pointing into $D(r)$, and $\vect{t}=\uvec{r}\times\vect{\nu}$ is the tangent so that $D(r)$ lies on the right of $\vect{t}$. The point $\vect{c}$ is the auxiliary point on the sphere used for the $l=0$ mode.}
  \label{fig:bcsht-schematic}
\end{figure}

The main difficulty in accurately computing $\mathcal{S}_{2L+K}[\mathbf{1}_D]$ and the contrast spectra $\mathcal{S}[\chi]$ and $\mathcal{S}[\chi_0]$ lies in integrating discontinuous functions over shells that intersect material interfaces.
On a spherical shell of radius $r$, suppose the scatterer is partitioned into piecewise homogeneous regions by $M$ closed interfaces $\Sigma_q=\partial V_q$ ($q=1,\dots,M$), which need not be star shaped and may be multiply connected or nested.
Let $D_q(r)=\{(\theta,\phi)\in\Sbb^2 : (r,\theta,\phi)\in V_q\}$ denote the spherical cross section of $V_q$ on the unit sphere. Let $\Gamma_q(r)=\partial D_q(r)$ denote its boundary intersection curve. Their local geometry is shown in Fig.~\ref{fig:bcsht-schematic}.
The piecewise constant material distribution on the shell can be written as $f(r,\Omega)=f_0+\sum_{q=1}^{M}\Delta f_q\,\mathbf{1}_{D_q(r)}(\Omega)$, where $f_0$ is the constant background value and $\Delta f_q=f_q^+-f_q^-$ is the material jump across $\Sigma_q$ from outside to inside.
Computing the material spectrum therefore reduces to evaluating the geometric indicator spectrum for each spherical cross section $D(r)=D_q(r)$,
\begin{equation}
  G_{kl}(r) = \int_{D(r)} Y_{kl}^*(\Omega)\,\dd\Omega = \mathcal{S}[\mathbf{1}_D]_{kl}(r), \qquad 0\le l\le B,\ -l\le k\le l.
\end{equation}

When a fixed angular grid directly samples $\mathbf{1}_D$, the actual material fraction inside cells crossing the interface is not resolved, introducing significant geometric discretization errors.
The BC-SHT adopted in this paper starts from the continuous interface and computes the boundary contribution of each material jump in four steps.
\begin{enumerate}
  \item Specify the shell radius $r$, maximum expansion degree $B$, and material parameters of each region.
  \item Find all closed intersection curves $\Gamma(r)$ between the sphere and the target interfaces. Along $\Gamma(r)$, take the unit conormal $\vect{\nu}$ tangent to the sphere and pointing into $D(r)$, and set the tangent to $\vect{t}=\uvec{r}\times\vect{\nu}$ so that $D(r)$ always lies on the right along $\vect{t}$.
  \item For modes of nonzero degree ($l\ge 1$), apply the spherical Gauss theorem to reduce the two dimensional surface integral to a one dimensional line integral along $\Gamma(r)$ \cite{hamilton2004}. For the $l=0$ mode, select an auxiliary point $\vect{c}$ on the sphere away from $\Gamma(r)$ and evaluate the integral using the spherical Stokes formula.
  \item Complete the geometric spectrum using the conjugate symmetry $G_{-k,l}=(-1)^k G_{kl}^*$ of the real indicator function. For each contrast, weight the geometric spectrum of each region by the jump across its interface and sum the contributions to obtain $\mathcal{S}[\chi]$ and $\mathcal{S}[\chi_0]$.
\end{enumerate}
The complete derivation is given in~\ref{app:bcsht}.
In implementation, BC-SHT can trace $\Gamma(r)$ using interval arithmetic and perform integration with a high order adaptive quadrature rule to compute the required material spectra to a given numerical tolerance.
In the comparison between the original and fast CFR algorithms in Section~4.2, the boundary Fourier moments on regular cross sections are computed using the type~1 nonuniform fast Fourier transform in FINUFFT \cite{barnett2019}, while critical cross sections still use adaptive quadrature.

\subsection{Upper bounds on the error}\label{subsec:theorems}
To isolate the influence of the truncation order $L$ on accuracy, this section assumes exact spherical surface integration on every shell and exact solutions of the radial integral equations~\eqref{eq:phi-mat} and~\eqref{eq:fnf-phi-mat}. Wherever $\mat{X}(r)$ is invertible, $\Tmat(r)=\mat{Y}(r)\mat{X}^{-1}(r)$ satisfies the continuous Riccati equation~\eqref{eq:riccati-t}. Error bound theorems with respect to the truncation scale $h=(L+1)^{-1}$ are stated below for traditional IITM, FNF-IITM, and CFR-IITM.
Fix a bounded, homogeneous, isotropic, nonmagnetic dielectric region $V$ strictly enclosed by a sphere of radius $R$ centered at the origin. Its boundary $\Sigma=\partial V$ consists of finitely many pairwise disjoint real analytic smooth closed surfaces not passing through the origin.
Further fix a background wavenumber $k_0>0$, a relative permittivity $\varepsilon_r\in\mathbb{C}$ satisfying $\ReOp\varepsilon_r>0$ and $\ImOp\varepsilon_r\ge 0$, and an admissible normal extension $\mathcal{P}$.
Let $S$ denote the exact far field complex amplitude of a given scattering channel in Eq.~\eqref{eq:scat-amp}, and let $S_L$ denote the computed result at truncation order $L$.
Keep the above parameters fixed as $L$ increases. For incident plane waves of unit amplitude, the constants $C>0$ and starting truncation orders $L_0$ in the theorems below are uniform over all incident and observation directions and all polarization combinations.

\begin{figure}[!htbp]
  \centering
  \includegraphics[width=0.95\linewidth]{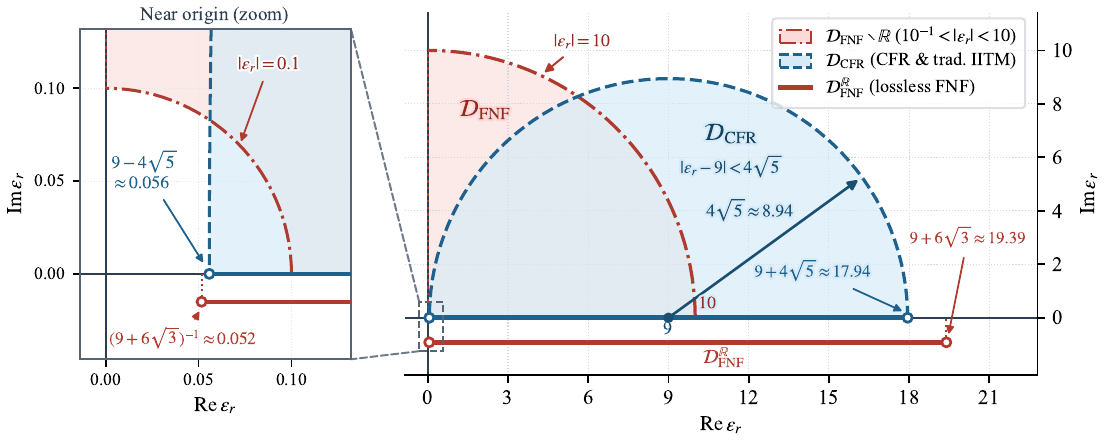}
  \caption{Schematic diagram of the permittivity sets $\mathcal{D}_{\mathrm{CFR}}$, $\mathcal{D}_{\mathrm{FNF}}$, and $\mathcal{D}_{\mathrm{FNF}}^{\mathbb{R}}$ in the first quadrant. The left panel shows local details near the origin, and $\mathcal{D}_{\mathrm{FNF}}^{\mathbb{R}}$ is slightly shifted downward to avoid overlap.}
  \label{fig:permittivity-domains}
\end{figure}

As illustrated in Fig.~\ref{fig:permittivity-domains}, define the permittivity domains
\begin{subequations}
  \begin{align}
    \mathcal{D}_{\mathrm{CFR}} &= \bigl\{\varepsilon_r\in\mathbb{C} : \ImOp\varepsilon_r\ge 0,\ \abs{\varepsilon_r-9}<4\sqrt{5}\bigr\}, \\
    \mathcal{D}_{\mathrm{FNF}}^{\mathbb{R}} &= \bigl((9+6\sqrt{3})^{-1},\, 9+6\sqrt{3}\bigr), \\
    \mathcal{D}_{\mathrm{FNF}} &= \bigl\{\varepsilon_r\in\mathbb{C} : \ReOp\varepsilon_r>0,\ \ImOp\varepsilon_r>0,\ 10^{-1}<\abs{\varepsilon_r}<10\bigr\}\cup\mathcal{D}_{\mathrm{FNF}}^{\mathbb{R}}.
  \end{align}
\end{subequations}

The theorems below follow the CFR and FNF normal extension conditions in Section~\ref{subsec:cfr}. In Theorems~\ref{thm:cfr}--\ref{thm:fnf-abs}, the normal tensor is extended smoothly with compact support in $\mathbb{R}^3$, which is satisfied by a smoothly truncated closest point normal extension. Theorem~\ref{thm:fnf-spheroid} uses the concentric extension $\mathcal{P}_0(\Omega)$ directly, which satisfies the FNF extension condition on shells intersecting the interface of a real analytic star shaped body.

\begin{theorem}[$O(h^3)$ error bound for CFR]\label{thm:cfr}
  If $\varepsilon_r\in\mathcal{D}_{\mathrm{CFR}}$ and $\mathcal{P}$ satisfies the CFR extension condition, then there exist constants $C>0$ and $L_0$ such that for all $L\ge L_0$ and all incident directions, observation directions, and polarization combinations,
  \begin{equation}
    \abs{S_L^{\mathrm{CFR}} - S} \le C h^3.
  \end{equation}
\end{theorem}

\begin{theorem}[$O(h^2\log(1/h))$ error bound for FNF in lossless media]\label{thm:fnf-real}
  If $\varepsilon_r\in\mathcal{D}_{\mathrm{FNF}}^{\mathbb{R}}$ and $\mathcal{P}$ satisfies the FNF extension condition, then there exist constants $C>0$ and $L_0$ such that for all $L\ge L_0$ and all incident directions, observation directions, and polarization combinations,
  \begin{equation}
    \abs{S_L^{\mathrm{FNF}} - S} \le C h^2 \log(1/h).
  \end{equation}
\end{theorem}

\begin{theorem}[Permittivity dependent error bound for FNF in lossy media]\label{thm:fnf-abs}
  If $\varepsilon_r\in\mathcal{D}_{\mathrm{FNF}}$ with $\ImOp\varepsilon_r>0$ and $\mathcal{P}$ satisfies the FNF extension condition, then for $\arg(\varepsilon_r)\in(0,\pi/2)$ there exist constants $C>0$ and $L_0$ such that for all $L\ge L_0$ and all incident directions, observation directions, and polarization combinations,
  \begin{equation}
    \abs{S_L^{\mathrm{FNF}} - S} \le C h^{2-\arg(\varepsilon_r)/(2\pi)}.
  \end{equation}
\end{theorem}

\begin{theorem}[$O(h^2)$ error bound for FNF with a concentric extension on a lossless prolate spheroid]\label{thm:fnf-spheroid}
  Let $V$ be a prolate spheroid centered at the origin with semiaxes $a>b>0$ and its major axis along the $z$ axis, and use the concentric extension $\mathcal{P}_0(\Omega)$. If $\varepsilon_r\in\mathcal{D}_{\mathrm{FNF}}^{\mathbb{R}}$, then there exist constants $C>0$ and $L_0$ such that for all $L\ge L_0$ and all incident directions, observation directions, and polarization combinations,
  \begin{equation}
    \abs{S_L^{\mathrm{FNF}} - S} \le C h^2.
  \end{equation}
\end{theorem}

\begin{theorem}[$O(h)$ error bound for traditional IITM]\label{thm:std-iitm}
  If $\varepsilon_r\in\mathcal{D}_{\mathrm{CFR}}$, then there exist constants $C>0$ and $L_0$ such that for all $L\ge L_0$ and all incident directions, observation directions, and polarization combinations,
  \begin{equation}
    \abs{S_L^{\mathrm{std}} - S} \le C h.
  \end{equation}
\end{theorem}

Theorems~\ref{thm:cfr}--\ref{thm:std-iitm} have been formally verified in Lean~4, and the complete formalized proof code is archived on Zenodo \cite{weng_2026_25150141} (\url{https://doi.org/10.5281/zenodo.25150141}).
Due to space limitations, the proof details are omitted in this paper.

\section{Numerical experiments and results}

This section uses two numerical examples. The first tests the convergence orders of the proposed algorithms with respect to $L$, and the second evaluates their computational efficiency on a heterogeneous computing platform.

\subsection{Convergence order verification for a small prolate spheroid}
\begin{figure}[!htbp]
  \centering
  \includegraphics[width=0.98\linewidth]{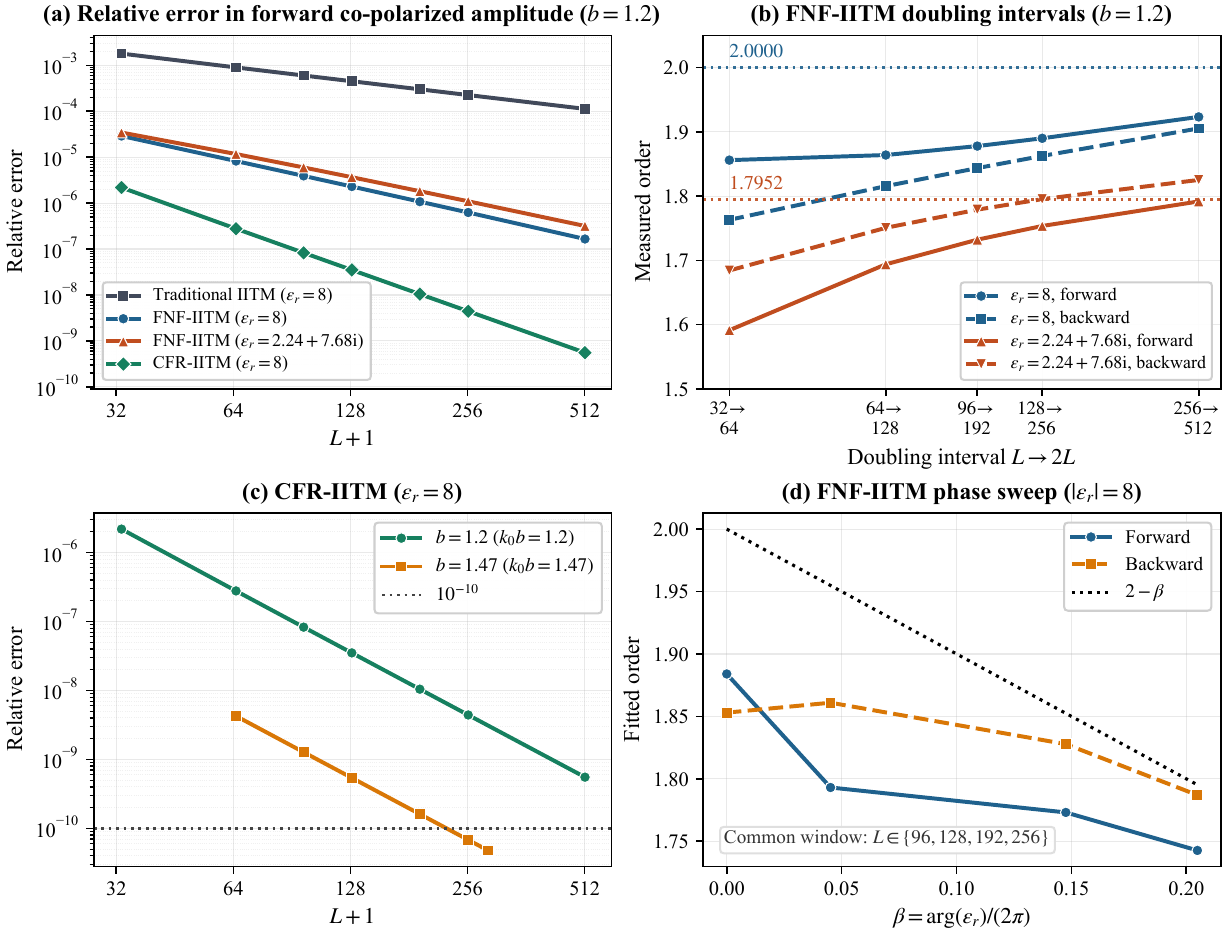}
  \caption{Scattering amplitude errors and convergence orders versus truncation order $L$ for traditional IITM, FNF-IITM, and CFR-IITM on a prolate spheroid ($k_0=1$, $a=1.5$). (a) Relative errors in the forward co-polarized scattering amplitude for the three algorithms at $b=1.2$. One FNF curve is for an absorbing medium with $\varepsilon_r=2.24+7.68\ii$, and the other three curves are for $\varepsilon_r=8$. (b) Measured forward and backward convergence orders of FNF on doubling intervals $L\to 2L$, with the same material settings as in (a). (c) Forward relative errors of CFR at $\varepsilon_r=8$ for $b=1.2$ and $b=1.47$. (d) Fitted convergence orders of FNF over the common window $L=96,128,192,256$ versus $\beta=\arg(\varepsilon_r)/(2\pi)$ at fixed modulus $\abs{\varepsilon_r}=8$.}
  \label{fig:exp001-phase}
\end{figure}

To separate the effects of spherical harmonic truncation and angular quadrature, this section considers an electrically small prolate spheroid with background wavenumber $k_0=1$ and semiaxes $(a,b)=(1.5,1.2)$. The concentric normal extension $\mathcal{P}_0(\Omega)$ is used, and a linearly polarized plane wave is incident along the major axis.
By rotational symmetry, only the $\abs{m}=1$ modes need to be computed. Angular integration on each shell uses $q=L+12$ Gauss--Legendre nodes on each polar cap separated by the material interface. At each truncation order $L$, all methods use the same radial grid and advance the solution using the eighth order main formula of DOP853 \cite{hairer1993}. The relative error of the forward scattering amplitude, $\abs{S_L-S_{\mathrm{ref}}}/\abs{S_{\mathrm{ref}}}$, is evaluated against a quadruple precision Fortran EBCM reference at order $N=32$ \cite{mishchenko2000}.
Every truncation order in the table is checked by refining both the radial steps and the reference solution. The sum of relative changes from radial discretization and reference refinement stays below $2\%$ of the measured error, ensuring that the measurements reflect spherical harmonic truncation convergence.
For different algorithms and permittivities, Table~\ref{tab:exp001-branches} gives the convergence orders obtained by logarithmic fitting over the common window $L=96,128,192,256$ and the effective convergence orders over the highest interval $L=256\to 512$. Figure~\ref{fig:exp001-phase} shows the error decay curves and the influence of the material phase angle.
At $\varepsilon_r=8$, $L=512$, and $1152$ radial steps, the forward relative errors of traditional IITM, FNF, and CFR are $1.1306\times 10^{-4}$, $1.6554\times 10^{-7}$, and $5.5321\times 10^{-10}$, respectively. Compared with traditional IITM, FNF and CFR reduce the error by factors of approximately $683$ and $2.04\times 10^{5}$, respectively.

\begin{table}[!htbp]
  \centering
  \small
  \setlength{\tabcolsep}{4.5pt}
  \caption{Convergence orders and relative errors in the forward scattering amplitude versus truncation order $L$ for different algorithms on the prolate spheroid ($a=1.5$, $b=1.2$, $k_0=1$). The EBCM reference solution was computed in quadruple precision, and the theoretical bound exponent for FNF at $\varepsilon_r=8+0\ii$ corresponds to Theorem~\ref{thm:fnf-spheroid}.}
  \label{tab:exp001-branches}
  \begin{tabular}{@{}llrrrr@{}}
    \toprule
    Method & $\varepsilon_r$ & \begin{tabular}[c]{@{}r@{}}Bound\\[-2pt]exponent\end{tabular} & \begin{tabular}[c]{@{}r@{}}Fitted\\[-2pt]order\end{tabular} & \begin{tabular}[c]{@{}r@{}}$256\to 512$\\[-2pt]order\end{tabular} & \begin{tabular}[c]{@{}r@{}}$L=512$\\[-2pt]error\end{tabular} \\
    \midrule
    Traditional IITM & $8+0\ii$ & $1.0000$ & $1.0062$ & $1.0026$ & $1.1306\times 10^{-4}$ \\
    FNF & $8+0\ii$ & $2.0000$ & $1.8840$ & $1.9232$ & $1.6554\times 10^{-7}$ \\
    FNF & $2.24+7.68\ii$ & $1.7952$ & $1.7426$ & $1.7917$ & $3.1797\times 10^{-7}$ \\
    FNF & $1+3\ii$ & $1.8012$ & $1.6749$ & $1.7159$ & $1.1156\times 10^{-7}$ \\
    CFR & $8+0\ii$ & $3.0000$ & $3.0092$ & $3.0038$ & $5.5321\times 10^{-10}$ \\
    \bottomrule
  \end{tabular}
\end{table}

Theorem~\ref{thm:fnf-abs} predicts how the material loss angle affects the convergence order of FNF in absorbing media. To test this dependence, four values of $\arg(\varepsilon_r)$ are examined at fixed modulus $\abs{\varepsilon_r}=8$. As shown in Table~\ref{tab:exp001-phase}, the fitted orders for forward and backward scattering generally decrease as the material phase angle increases, consistent with the upper bound exponent $2-\arg(\varepsilon_r)/(2\pi)$.
For the nearly spherical prolate spheroid with $b=1.47$, CFR already reaches a relative error of $4.7910\times 10^{-11}$ at $L=288$. Refining the radial steps from $384$ to $768$ gives a relative change of only $1.124\times 10^{-13}$.

\begin{table}[!htbp]
  \centering
  \small
  \setlength{\tabcolsep}{6pt}
  \caption{Material phase angle sweep for FNF at fixed modulus $\abs{\varepsilon_r}=8$ over the common window $L=96,128,192,256$.}
  \label{tab:exp001-phase}
  \begin{tabular}{@{}lrrr@{}}
    \toprule
    \begin{tabular}[c]{@{}l@{}}Relative\\[-2pt]permittivity $\varepsilon_r$\end{tabular} & \begin{tabular}[c]{@{}r@{}}Theoretical\\[-2pt]bound exp.\end{tabular} & \begin{tabular}[c]{@{}r@{}}Forward\\[-2pt]fitted order\end{tabular} & \begin{tabular}[c]{@{}r@{}}Backward\\[-2pt]fitted order\end{tabular} \\
    \midrule
    $8+0\ii$ & $2.0000$ & $1.8840$ & $1.8530$ \\
    $7.68+2.24\ii$ & $1.9548$ & $1.7930$ & $1.8609$ \\
    $4.8+6.4\ii$ & $1.8524$ & $1.7730$ & $1.8278$ \\
    $2.24+7.68\ii$ & $1.7952$ & $1.7426$ & $1.7869$ \\
    \bottomrule
  \end{tabular}
\end{table}

\subsection{Accuracy and computational efficiency analysis}
Numerical experiments are performed on a heterogeneous computing platform equipped with an Intel Xeon Platinum 8272CL CPU\footnote{Four physical CPU cores were allocated to this computation in the experimental environment.} and an NVIDIA Tesla V100-SXM2-32GB GPU. The CPU efficiently computes the spherical harmonic spectral coefficients, and the GPU performs Gaunt assembly, $\Umat$-matrix construction, and radial propagation.
The test target is a lossy triaxial ellipsoid with high dielectric contrast. Its semiaxes are $(0.75,1.0,1.5)$, its relative permittivity is $\varepsilon_r=4+1.5\ii$, the background wavenumber is $k_0=1$, and the normal tensor has bandwidth $K=92$.
The incident direction is $(\theta^i,\phi^i)=(55^\circ,35^\circ)$. On the two azimuthal planes $\phi^s=0^\circ$ and $90^\circ$, $\theta^s\in[0^\circ,180^\circ]$ is sampled every $5^\circ$, yielding $74$ pairs of scattering angles. The relative error across all four complex scattering amplitude entries is defined by the relative $\ell_2$ norm $\bigl(\sum_j\norm{\mat{S}_j-\mat{S}_{j,\mathrm{ref}}}_{\mathrm{F}}^2/\sum_j\norm{\mat{S}_{j,\mathrm{ref}}}_{\mathrm{F}}^2\bigr)^{1/2}$.
On a nonuniform radial RK4 grid segmented at the critical radii, a reference solution is computed using CFR at $L=56$ and $N_r=512$. Increasing $L$ from $48$ to $56$ gives a relative change of $4.72\times 10^{-7}$ in the computed solution.

\begin{figure}[!htbp]
  \centering
  \includegraphics[width=0.98\linewidth]{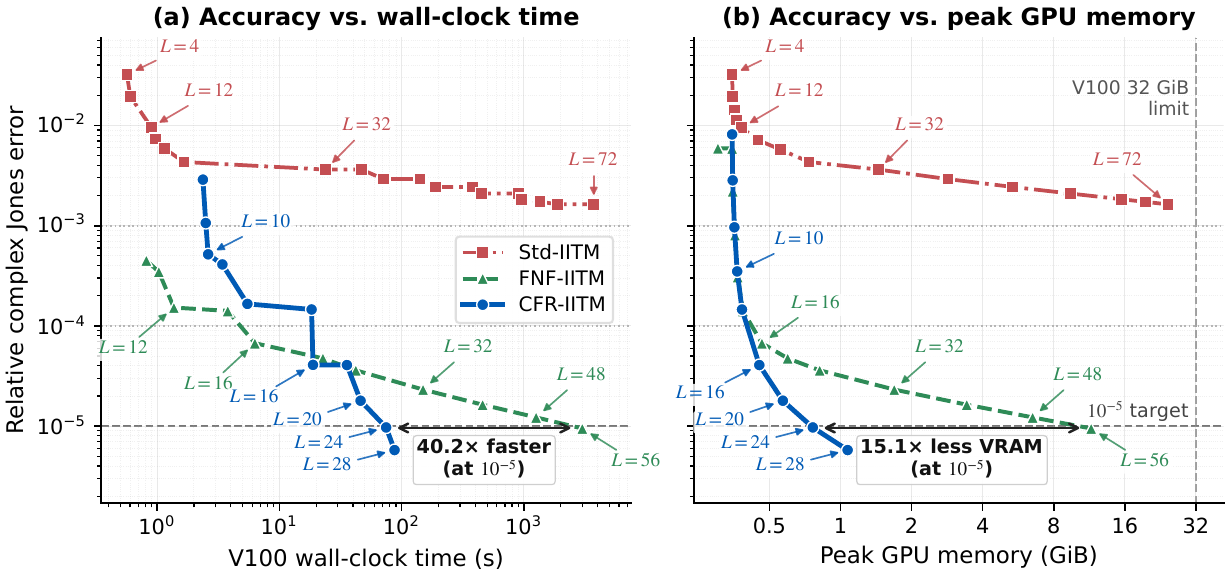}
  \caption{Pareto frontier comparison between scattering accuracy and computational cost on the V100 platform for the lossy triaxial ellipsoid with high dielectric contrast.}
  \label{fig:exp019-pareto}
\end{figure}

Table~\ref{tab:exp019-cost} and Fig.~\ref{fig:exp019-pareto} compare the measured runtimes and peak GPU memory usage required to reach three relative error targets for the scattering amplitude ($10^{-3}$, $10^{-4}$, and $10^{-5}$) on the same RK4 grids.
It should be noted that the Pareto frontier experiments in Table~\ref{tab:exp019-cost} and Fig.~\ref{fig:exp019-pareto} do not use the two $O(L^5)$ fast algorithms in~\ref{app:cfr-fast}.
As a baseline, even when $L$ is increased to $72$ with $256$ radial steps, traditional IITM takes $3721.30\ \text{s}$ and has a peak GPU memory usage of $24970\ \text{MiB}$. Its relative error remains at $1.6325\times 10^{-3}$, meeting none of the three targets.
In contrast, both IC-IITM algorithms reach all three accuracy targets with much lower truncation orders and resource costs than traditional IITM. Across different accuracy regimes, they jointly form the Pareto frontier between scattering accuracy and computational cost.
For the $10^{-3}$ and $10^{-4}$ targets, FNF and CFR require only $L=8\text{--}16$, with runtimes from $1.08$ to $18.83\ \text{s}$ and peak GPU memory usage below $480\ \text{MiB}$.
For the high accuracy target of $10^{-5}$, CFR reaches the threshold at $L=24$ in $74.64\ \text{s}$ using $782\ \text{MiB}$ of peak GPU memory. Compared with the traditional IITM run at $L=72$ that still misses the $10^{-3}$ target, CFR reduces runtime and peak GPU memory usage by factors of nearly $50$ and about $31.9$, respectively.
In an internal comparison of the two proposed algorithms, FNF avoids the extra spectral construction of degree $2L+K$ for the looser $10^{-3}$ and $10^{-4}$ targets. Its runtime is therefore about $41\%$ and $33\%$ of the CFR runtime, respectively.
At the $10^{-5}$ target, however, absorption slows the convergence of FNF and forces it to increase $L$ to $56$, taking $2998.84\ \text{s}$ and $11806\ \text{MiB}$ of peak GPU memory. At this accuracy level, FNF takes $40.2$ times as long as CFR and uses $15.1$ times as much GPU memory at peak.
In addition, with the same $256$ radial steps, increasing $L$ from $24$ to $28$ in CFR lowers the relative error to $5.769\times 10^{-6}$. The runtime increases only to $87.41\ \text{s}$ and peak GPU memory usage to $1098\ \text{MiB}$.

\begin{table}[!htbp]
  \centering
  \small
  \setlength{\tabcolsep}{3.5pt}
  \caption{Measured computational cost on a V100 GPU to reach given relative error targets for the scattering amplitude of the lossy triaxial ellipsoid ($k_0=1$, $\varepsilon_r=4+1.5\ii$). At $L=72$ with $256$ radial steps, the relative error of traditional IITM is still $1.63\times 10^{-3}$, meeting none of the targets.}
  \label{tab:exp019-cost}
  \begin{tabular}{@{}rrlrrrr@{}}
    \toprule
    Target & RK4 steps & Method & Min.\ $L$ & Relative error & Runtime ($\text{s}$) & Memory ($\text{MiB}$) \\
    \midrule
    $10^{-3}$ & $16$ & FNF & $8$ & $8.990\times 10^{-4}$ & $1.08$ & $366$ \\
    $10^{-3}$ & $16$ & CFR & $10$ & $5.181\times 10^{-4}$ & $2.62$ & $374$ \\
    \midrule
    $10^{-4}$ & $128$ & FNF & $16$ & $6.718\times 10^{-5}$ & $6.31$ & $476$ \\
    $10^{-4}$ & $128$ & CFR & $16$ & $4.084\times 10^{-5}$ & $18.83$ & $464$ \\
    \midrule
    $10^{-5}$ & $256$ & FNF & $56$ & $9.469\times 10^{-6}$ & $2998.84$ & $11806$ \\
    $10^{-5}$ & $256$ & CFR & $24$ & $9.698\times 10^{-6}$ & $74.64$ & $782$ \\
    \bottomrule
  \end{tabular}
\end{table}

To compare the computational cost of the two CFR implementations as the truncation order $L$ increases, the triaxial ellipsoid above is scaled uniformly to $k_0 R = 10\pi$, where $R$ is the largest semiaxis.
With $k_0 = 1$, the three semiaxes are $(5\pi,\,20\pi/3,\,10\pi)$, while $\varepsilon_r = 4 + 1.5\ii$ and the normal spectral bandwidth $K = 92$ remain unchanged.
Split at the intermediate semiaxis, each of the two radial intervals uses a cosine grid of $128$ steps ($N_r = 256$ steps in total).

The original algorithm requires $O(L^6)$ operations per step for both material elimination and radial propagation, whereas the fast algorithm reduces both to $O(L^5)$.
Both algorithms use the same spectral algorithm and radial grid, and every run is performed in double precision on a single V100 GPU.
Table~\ref{tab:exp019-fast} compares the total wall clock time and the relative difference of the full final $\Tmat$ matrix between the two algorithms.
The speedup is the ratio of the total wall clock time of the original algorithm to that of the fast algorithm, and the relative difference is defined as $\norm{\Tmat_{\mathrm{new}} - \Tmat_{\mathrm{old}}}_{\mathrm{F}}/\norm{\Tmat_{\mathrm{old}}}_{\mathrm{F}}$.

\begin{table}[!htbp]
  \centering
  \small
  \setlength{\tabcolsep}{6pt}
  \caption{Comparison of the full $\Tmat$ matrix on the scaled triaxial ellipsoid ($k_0 R = 10\pi,\,N_r = 256$).}
  \label{tab:exp019-fast}
  \begin{tabular}{rrrrr}
    \toprule
    $L$ & Original ($\text{s}$) & Fast ($\text{s}$) & Wall clock speedup & Relative difference \\
    \midrule
    $48$ & $763.08$ & $312.27$ & $2.44$ & $1.1203\times 10^{-13}$ \\
    $66$ & $4515.24$ & $1344.03$ & $3.36$ & $1.2001\times 10^{-13}$ \\
    $80$ & $13788.18$ & $3265.67$ & $4.22$ & $1.2560\times 10^{-13}$ \\
    \bottomrule
  \end{tabular}
\end{table}

As $L$ increases from $48$ to $80$, the total wall clock speedup rises from $2.44$ to $4.22$.
Across all three truncation orders, the relative difference in the full final $\Tmat$ matrix stays below $1.3\times 10^{-13}$.

\section{Discussion and conclusions}
Where a spherical integration shell intersects the target surface, traditional IITM directly truncates the spherical harmonic expansions of discontinuous material parameters and fields. This truncation causes a Gibbs effect and limits the scattering amplitude to first order convergence in $L$. Quadrature over grid cells that cross the interface also incurs large errors. To address these issues, this paper proposes IC-IITM and implements it on a heterogeneous computing platform.
Starting from the VIE, this paper uses the interface normal projection tensor to construct two new material coupling matrices $\Umat$ for FNF-IITM and CFR-IITM that preserve field continuity across interfaces. After radial singularity elimination, the subsequent $T$-matrix radial iteration algorithms remain unchanged.
In addition, BC-SHT is developed for piecewise homogeneous media to effectively control spherical surface integration errors across interfaces. Spin-weighted spherical harmonic expansions in the circular polarization basis and generalized Gaunt coefficients are also introduced. Together, for three dimensional targets, they reduce the cost of assembling the material and normal projection matrices on each shell from $O(L^6)$ for direct two dimensional angular quadrature to $O(L^5)$.
In addition, this paper further reduces the per step matrix operation count of both CFR material elimination and radial propagation to $O(L^5)$.
Five error upper bound theorems covering traditional IITM, FNF, and CFR have been formally verified in Lean~4.
Numerical experiments on a small prolate spheroid and a lossy triaxial ellipsoid with high dielectric contrast show good overall agreement with the reference solutions. On the prolate spheroid at the same truncation order, the proposed algorithms reduce the scattering amplitude error by roughly 3 to 5 orders of magnitude compared with traditional IITM. Across different accuracy requirements, IC-IITM reaches the Pareto frontier between computational cost and scattering accuracy, significantly outperforming traditional IITM.

It should be noted that the theoretical derivations and matrix assembly algorithms in this paper are developed for three dimensional targets without symmetry.
When a scatterer has continuous rotational symmetry about the expansion axis, different azimuthal modes $m$ decouple completely and can be solved independently for each $m$ \cite{bi2013_eff}.
When a target has $N$-fold rotational symmetry, geometric symmetry can also be exploited for matrix block reduction \cite{hu2021}, further simplifying material matrix assembly and radial propagation and lowering computational cost.
Future work will study normal extensions for nested targets with multiple interfaces and three dimensional cross validation against commercial software. It will also couple the method with adaptive radial integration for targets of large aspect ratio and extend parallel acceleration across multiple GPUs for electrically larger targets.

\appendix
\section{Linearized integration and radial scaling for the matrix Riccati equation}\label{app:scaling}

\subsection{Equivalence proof using the Bernoulli substitution and formulas for the RK4 step}\label{app:rk4-step}
Suppose the auxiliary matrices $\mat{X}(r)$ and $\mat{Y}(r)$ satisfy the first order linear matrix differential system~\eqref{eq:lifted-xy}, with $\mat{X}(r)$ invertible on $[R_{p-1},R_p]$, and define $\Tmat(r)=\mat{Y}(r)\mat{X}^{-1}(r)$.
Differentiating $\mat{Y}=\Tmat\mat{X}$ with respect to $r$ and substituting Eq.~\eqref{eq:lifted-xy} give
\begin{equation}
  \begin{split}
    \frac{\dd\Tmat}{\dd r}
    &= \Bigl(\frac{\dd\mat{Y}}{\dd r} - \Tmat\frac{\dd\mat{X}}{\dd r}\Bigr)\mat{X}^{-1} \\
    &= \ii k_0\bigl(\mat{J}^{\trans} + \Tmat\mat{H}^{\trans}\bigr)\Umat(r)\bigl(\mat{J}\mat{X} + \mat{H}\mat{Y}\bigr)\mat{X}^{-1} \\
    &= \ii k_0\bigl(\mat{J}^{\trans} + \Tmat\mat{H}^{\trans}\bigr)\Umat(r)\bigl(\mat{J} + \mat{H}\Tmat\bigr),
  \end{split}
\end{equation}
which shows that $\Tmat(r)$ satisfies the matrix Riccati differential equation~\eqref{eq:riccati-t}.

To write the RK4 propagation step, denote the block state matrix by $\mat{W}(r)=[\mat{X}(r);\,\mat{Y}(r)]$ and the block coefficient operator by
\begin{equation}
  \mathcal{M}(r) = \ii k_0
  \begin{pmatrix}
    -\mat{H}^{\trans}(r)\Umat(r)\mat{J}(r) & -\mat{H}^{\trans}(r)\Umat(r)\mat{H}(r) \\
    \mat{J}^{\trans}(r)\Umat(r)\mat{J}(r)  & \mat{J}^{\trans}(r)\Umat(r)\mat{H}(r)
  \end{pmatrix},
\end{equation}
so Eq.~\eqref{eq:lifted-xy} reads $\dd\mat{W}/\dd r = \mathcal{M}(r)\mat{W}(r)$.
On $[R_{p-1},R_p]$ with step size $h_p=R_p-R_{p-1}$, midpoint $r_p=R_{p-1}+h_p/2$, and initial value $\mat{W}_0=[\mat{I};\,\Tmat(R_{p-1})]$, classical RK4 evaluates four stage slopes within each step,
\begin{subequations}
  \begin{align}
    \mat{K}_1 &= \mathcal{M}(R_{p-1})\mat{W}_0, &
    \mat{K}_2 &= \mathcal{M}(r_p)\Bigl(\mat{W}_0 + \frac{h_p}{2}\mat{K}_1\Bigr), \\
    \mat{K}_3 &= \mathcal{M}(r_p)\Bigl(\mat{W}_0 + \frac{h_p}{2}\mat{K}_2\Bigr), &
    \mat{K}_4 &= \mathcal{M}(R_p)\bigl(\mat{W}_0 + h_p\mat{K}_3\bigr),
  \end{align}
\end{subequations}
which completes the single step update $\mat{W}(R_p)=\mat{W}_0+\frac{h_p}{6}(\mat{K}_1+2\mat{K}_2+2\mat{K}_3+\mat{K}_4)$, after which $\Tmat(R_p)=\mat{Y}(R_p)\mat{X}^{-1}(R_p)$ is recovered by a linear solve at the right endpoint.
The high order DOP853 method performs explicit multistage integration of $\dd\mat{W}/\dd r=\mathcal{M}(r)\mat{W}(r)$ in the same manner.

\subsection{Local scaling in radial propagation}
When the truncation order $L$ is high while the local electrical radius $x=k_0 r$ is small, the spherical Bessel function of the first kind $j_n(x)$ rapidly underflows as $n$ increases. Meanwhile, the spherical Hankel function of the first kind $h_n^{(1)}(x)$ and the spherical Neumann function $y_n(x)$ rapidly overflow.
In the unscaled spherical wave basis, the condition numbers of the radial function matrices $(\mat{J},\mat{H})$ and linearized auxiliary matrices $(\mat{X},\mat{Y})$ grow exponentially with $L$ and may even exceed the IEEE-754 double precision range. Related scaling issues and treatments for high order spherical functions are discussed in Ref.~\cite{doicu2019}.

To address this issue, a set of local scale factors $s_n(x)$ is fixed within each radial propagation step and assembled into a diagonal scaling matrix $\mat{S}$. The scaled radial function matrices then satisfy $\widetilde{\mat{J}}=\mat{J}\mat{S}$ and $\widetilde{\mat{H}}=\mat{H}\mat{S}^{-1}$.
Specifically, the electrically small prolate spheroid in Section~4.1 uses $s_n(x)=n\,(2n-1)!!/x^{n+2}$ for $x\le 2$, while the general three dimensional path and larger $x$ cases use the envelope scale
\begin{equation}
  s_n(x) = \max\Bigl\{1,\,\abs{h_n^{(1)}(x)},\,\Bigl\lvert\frac{1}{x}\frac{\dd}{\dd x}\bigl[x h_n^{(1)}(x)\bigr]\Bigr\rvert\Bigr\}.
\end{equation}
In implementation, the scaled radial components $s_n j_n(x)$ and $h_n^{(1)}(x)/s_n$ are evaluated using extended precision or logarithmic scaling to avoid intermediate overflow and underflow from factorials and powers.
Invariance of the physical fields requires the scaled expansion coefficients to satisfy $\widetilde{\mat{a}}=\mat{S}^{-1}\mat{a}$ and $\widetilde{\mat{f}}=\mat{S}\mat{f}$, so the scaled $T$-matrix satisfies $\widetilde{\Tmat}=\mat{S}\Tmat\mat{S}$.
Because $\mat{S}$ is held constant within each step, Eq.~\eqref{eq:lifted-xy} acquires no additional scale derivative terms.
At the transition between adjacent intervals, let $\mat{Q}=\mat{S}_{\mathrm{new}}\mat{S}_{\mathrm{old}}^{-1}$. The diagonal congruence transformation $\widetilde{\Tmat}_{\mathrm{new}}=\mat{Q}\widetilde{\Tmat}_{\mathrm{old}}\mat{Q}$ updates the basis and effectively alleviates extreme scale differences among high order modes.

\section{Derivation of BC-SHT}\label{app:bcsht}
On a spherical shell of radius $r$, describe a material field $f(r,\Omega)$ in terms of the spherical direction $\Omega=(\theta,\phi)$. Its SHT expansion coefficients are
\begin{equation}
  \hat{f}_{kl}(r) = \mathcal{S}[f]_{kl}(r) = \int_{\Sbb^2} f(r,\Omega)Y_{kl}^{*}(\Omega)\,\dd\Omega,
\end{equation}
where $0\le l\le B$, $-l\le k\le l$, and $\dd\Omega=\sin\theta\,\dd\theta\,\dd\phi$. The orthonormal scalar spherical harmonics satisfy $Y_{00}=1/\sqrt{4\pi}$ and the spherical Laplacian eigenrelation $\Delta_S Y_{kl}=-l(l+1)Y_{kl}$.

Suppose the scatterer is divided into piecewise homogeneous regions by $M$ closed interfaces $\Sigma_q=\partial V_q$ ($q=1,\dots,M$), which need not be star shaped and may be multiply connected or nested.
For a fixed shell radius $r$, let $D_q(r)=\{(\theta,\phi)\in\Sbb^2 : (r,\theta,\phi)\in V_q\}$ denote the spherical cross section of $V_q$ on the unit sphere. Its boundary intersection curve $\Gamma_q(r)=\partial D_q(r)$ may consist of multiple closed connected components.
The piecewise constant material field on the shell is written as $f(r,\Omega)=f_0+\sum_{q=1}^{M}\Delta f_q\,\mathbf{1}_{D_q(r)}(\Omega)$, where $f_0$ is the constant exterior background value and $\Delta f_q=f_q^+-f_q^-$ is the jump across $\Sigma_q$ from $f_q^-$ outside to $f_q^+$ inside. Substituting this expression into the coefficient definition gives
\begin{equation}
  \hat{f}_{kl}(r) = \sqrt{4\pi}\,f_0\delta_{k0}\delta_{l0} + \sum_{q=1}^{M}\Delta f_q\,G_{kl}^{(q)}(r), \quad
  G_{kl}^{(q)}(r) = \int_{D_q(r)} Y_{kl}^{*}(\Omega)\,\dd\Omega.
\end{equation}
In the above equation, the material parameters $f_0$ and $\Delta f_q$ appear outside the integrals. Computing the material spherical harmonic coefficients therefore reduces to evaluating the geometric spectrum $G_{kl}$ of $\mathbf{1}_D$ on each spherical cross section $D=D_q(r)$ with boundary $\Gamma=\partial D$.

As shown in Fig.~\ref{fig:bcsht-schematic}, the boundary orientation is defined along $\Gamma$. Let $\uvec{r}$ be the outward unit normal of the sphere, and let $\uvec{n}$ be the outward unit normal of $\Sigma_q$ pointing out of $V_q$.
At transverse intersections, projecting $-\uvec{n}$ onto the spherical tangent plane and normalizing give the inward unit conormal $\vect{\nu}=-(\mat{I}-\uvec{r}\uvec{r}^{\trans})\uvec{n}/\abs{(\mat{I}-\uvec{r}\uvec{r}^{\trans})\uvec{n}}$ pointing into $D$. The outward conormal is $\vect{n}_{\mathrm{out}}=-\vect{\nu}$, and the boundary tangent is $\vect{t}=\uvec{r}\times\vect{\nu}$, so that $D$ lies on the right along $\vect{t}$.

For coefficients of nonzero degree ($l\ge 1$), applying the spherical Gauss divergence theorem $\int_D \nabla_S\cdot\vect{F}\,\dd\Omega=\oint_{\Gamma}\vect{F}\cdot\vect{n}_{\mathrm{out}}\,\dd s$ to the spherical tangent field $\vect{F}=\nabla_S Y_{kl}^{*}$ gives
\begin{equation}
  \begin{split}
    -l(l+1)G_{kl}
    &= \int_{D} \Delta_S Y_{kl}^{*}\,\dd\Omega
     = \int_{D} \nabla_S\cdot\bigl(\nabla_S Y_{kl}^{*}\bigr)\,\dd\Omega \\
    &= \oint_{\Gamma} \nabla_S Y_{kl}^{*}\cdot(-\vect{\nu})\,\dd s,
  \end{split}
\end{equation}
so the geometric spectrum for $l\ge 1$ reduces to a line integral over $\Gamma$~\cite{hamilton2004},
\begin{equation}
  G_{kl} = \frac{1}{l(l+1)}\oint_{\Gamma} \nabla_S Y_{kl}^{*}\cdot\vect{\nu}\,\dd s \qquad (l \ge 1).
\end{equation}

For the $l=0$ coefficient, $\Delta_S Y_{00}=0$, so the spherical area $\abs{D}=\int_D\dd\Omega$ is needed, giving $G_{00}=\abs{D}/\sqrt{4\pi}$.
The same intersection curve $\Gamma$ can be used to compute $G_{00}$. Choose an auxiliary point $\vect{c}$ on the unit sphere away from $\Gamma$, with angular coordinates $\Omega_c=(\theta_c,\phi_c)$, and define the boundary integral \cite{binysh2018}
\begin{equation}
  A = \oint_{\Gamma} \frac{\vect{c}\cdot(\vect{t}\times\uvec{r})}{1-\vect{c}\cdot\uvec{r}}\,\dd s.
\end{equation}
By the spherical Stokes theorem with $D$ lying on the right of $\Gamma$, any multiply connected spherical domain $D$ satisfies
\begin{equation}
  \abs{D} =
  \begin{cases}
    -A, & \vect{c}\notin D, \\
    4\pi - A, & \vect{c}\in D.
  \end{cases}
\end{equation}
Substituting each area $\abs{D_q}=4\pi\,\mathbf{1}_{D_q}(\Omega_c)-A_q$ into $\hat{f}_{00}$ and combining terms give the unified formula
\begin{equation}\label{eq:bcsht-f00}
  \hat{f}_{00}(r) = \sqrt{4\pi}\,f(r,\Omega_c) - \frac{1}{\sqrt{4\pi}}\sum_{q=1}^{M}\Delta f_q\,A_q.
\end{equation}
The final area and the $l=0$ coefficient are independent of the choice of $\vect{c}$. Whenever $\vect{c}$ moves across an interface, the two terms on the right side of Eq.~\eqref{eq:bcsht-f00} change by equal and opposite amounts.
In numerical quadrature, cancellation errors may occur on small closed loops or near critical tangency points. To suppress them, a constant reference covector $\vect{a}_0$ in Cartesian coordinates evaluated at a base point can be subtracted on each connected component. Because $\oint_{\Gamma}\vect{a}_0\cdot\dd\uvec{r}=\vect{a}_0\cdot\oint_{\Gamma}\dd\uvec{r}=0$ in ambient Cartesian coordinates, the exact integral value is unchanged.

Because the indicator function $\mathbf{1}_{D_q}$ is real valued, the geometric spectrum of each region satisfies conjugate symmetry,
\begin{equation}
  G_{-k,l}^{(q)} = (-1)^k \bigl[G_{kl}^{(q)}\bigr]^{*}.
\end{equation}
Thus, it suffices to compute the geometric spectrum for $k\ge 0$ and fill the remaining modes by conjugate symmetry. Weighting the geometric spectrum of each interface by the jumps in $\chi$ and $\chi_0$ and summing over all interfaces then gives both contrast spherical harmonic spectra simultaneously,
\begin{equation}
  \mathcal{S}[\chi]_{kl} = \sum_{q=1}^{M}(\varepsilon_q^+ - \varepsilon_q^-)G_{kl}^{(q)}, \qquad
  \mathcal{S}[\chi_0]_{kl} = \sum_{q=1}^{M}\Bigl(\frac{1}{\varepsilon_q^-} - \frac{1}{\varepsilon_q^+}\Bigr)G_{kl}^{(q)},
\end{equation}
where $\chi_0=\chi=0$ in the vacuum background. When $M=1$, $\varepsilon_1^-=1$, and $\varepsilon_1^+=\varepsilon_r$, these expressions reduce to those for a single homogeneous target.

\section{\texorpdfstring{$O(L^5)$}{O(L^5)} algorithms for CFR material elimination and radial propagation}\label{app:cfr-fast}

\subsection{\texorpdfstring{$O(L^5)$}{O(L^5)} algorithm for the CFR material coupling matrix}\label{app:cfr-mat}
Write Eq.~\eqref{eq:u-cfr} as
\begin{equation}\label{eq:app-cfr-uk}
  \Umat\mat{K} = (k_0 r)^2(\mat{B}-\mat{A}), \qquad
  \mat{K} = \mat{A} + \mat{R}_r(\mat{B}-\mat{A}).
\end{equation}
The standard algorithm solves directly for all $3N_m+1$ rows of $\Umat$.
For column by column recurrence, all orders $m=-n,\dots,n$ and components of the same degree $n$ are grouped together.
Degree $0$ contains only one radial component, and each degree $n\ge 1$ has $3(2n+1)$ components.
Let $\mat{A}_{n,n'}$ denote the matrix block formed by the rows of degree $n$ and the columns of degree $n'$.
For example, $\mat{A}_{2,1}$ has $15$ rows and $9$ columns.

Multiplying by $\cos\theta$ and truncating at degree $L$ define the corresponding matrix $\mat{Z}_L$ via Eq.~\eqref{eq:scalar-gaunt-block},
\begin{equation}\label{eq:app-cfr-zl}
  (\mat{Z}_L)_{mn,m'n'} = \int_{\Sbb^2} \mat{Y}_{mn}^{\dagger}(\Omega)\cos\theta\,\mat{Y}_{m'n'}(\Omega)\,\dd\Omega, \qquad n,n'\le L.
\end{equation}
To obtain the full matrix $\Umat$, two quantities are first computed from the material matrices, namely the commutator $\Delta\Umat = \mat{Z}_L\Umat - \Umat\mat{Z}_L$ and the degree $L$ columns $\Umat_{:,L}$, where a colon denotes all rows or columns in the corresponding position.
The commutator provides a recurrence between columns of adjacent degrees, and the degree $L$ columns provide the starting point.
The remaining columns of $\Umat$ can then be computed downward from degree $L$.

In a Fourier expansion, $\cos\theta\,e^{\ii n\theta} = \frac{1}{2}(e^{\ii(n+1)\theta}+e^{\ii(n-1)\theta})$, so only the two neighboring modes appear.
On the sphere, $\cos\theta = \sqrt{4\pi/3}\,Y_{0,1}$.
The calculation below is carried out in the circular polarization basis of Section~3.3.
By Eq.~\eqref{eq:scalar-gaunt-block}, the three components can be treated separately.
Writing ${}_{s}Y_{\ell m}$ from Eq.~(C1a) of Appendix~C in Ref.~\cite{dai2014} as ${}_{s}Y_{mn}$ in the notation of this paper, fixed $m$ and $s$ satisfy (retaining only the raising term for $n=0$)
\begin{equation}\label{eq:app-cfr-costheta}
  \begin{aligned}
    \cos\theta\,({}_{s}Y_{mn}) &= a_{n+1}({}_{s}Y_{m,n+1}) - \frac{ms}{n(n+1)}({}_{s}Y_{mn}) + a_n({}_{s}Y_{m,n-1}), \\
    a_n &= \frac{1}{n}\sqrt{\frac{(n^2-m^2)(n^2-s^2)}{4n^2-1}} \qquad (n\ge 1).
  \end{aligned}
\end{equation}
From the degrees appearing on both sides of Eq.~\eqref{eq:app-cfr-costheta}, $n$ changes by at most one, so $\mat{Z}_L$ is block tridiagonal as illustrated in Fig.~\ref{fig:cfr-block-structure}.

For the degree $L$ columns, $\mat{Z}_L\Umat$ uses only the degree $L$ columns of $\Umat$, whereas $\Umat\mat{Z}_L$ also involves the degree $L-1$ columns.
Given $\Delta\Umat$ and $\Umat_{:,L}$, the columns $\Umat_{:,L-1}$ can therefore be determined.
For any matrix $\mat{M}$ of the same dimension, write
\begin{equation}\label{eq:app-cfr-delta}
  \Delta\mat{M} = \mat{Z}_L\mat{M} - \mat{M}\mat{Z}_L.
\end{equation}

\begin{figure}[!htbp]
  \centering
  \begin{tikzpicture}[
    font=\footnotesize,
    cell/.style={draw=black!45, line width=0.35pt, minimum width=0.78cm, minimum height=0.56cm, inner sep=0pt, anchor=north west}
  ]
    \begin{scope}[xshift=0cm]
      \node[anchor=south] at (1.82, 0.42) {$\mat{A}$};
      \node[anchor=south west, inner sep=0.5pt, font=\scriptsize] at (-0.05, 0.08) {$n'$};
      \node[anchor=north east, inner sep=0.5pt, font=\scriptsize] at (-0.05, 0.06) {$n$};
      \draw[black!55, line width=0.35pt] (-0.28, 0.28) -- (0.20, -0.04);
      \foreach \j in {0,1,2,3} {
        \node[font=\scriptsize] at ({0.26 + \j*0.78 + 0.39}, 0.16) {$\j$};
      }
      \foreach \i in {0,1,2,3} {
        \node[font=\scriptsize] at (0.06, {-\i*0.56 - 0.28}) {$\i$};
        \foreach \j in {0,1,2,3} {
          \node[cell, fill=blue!9] at ({0.26 + \j*0.78}, {-\i*0.56}) {$\mat{A}_{\i,\j}$};
        }
      }
    \end{scope}

    \begin{scope}[xshift=4.15cm]
      \node[anchor=south] at (1.82, 0.42) {$\mat{Z}_L$};
      \node[anchor=south west, inner sep=0.5pt, font=\scriptsize] at (-0.05, 0.08) {$n'$};
      \node[anchor=north east, inner sep=0.5pt, font=\scriptsize] at (-0.05, 0.06) {$n$};
      \draw[black!55, line width=0.35pt] (-0.28, 0.28) -- (0.20, -0.04);
      \foreach \j in {0,1,2,3} {
        \node[font=\scriptsize] at ({0.26 + \j*0.78 + 0.39}, 0.16) {$\j$};
      }
      \foreach \i in {0,1,2,3} {
        \node[font=\scriptsize] at (0.06, {-\i*0.56 - 0.28}) {$\i$};
        \foreach \j in {0,1,2,3} {
          \ifnum\i=0\relax
            \ifnum\j=0\relax
              \node[cell, fill=white, text=black!60] at ({0.26 + \j*0.78}, {-\i*0.56}) {$0$};
            \else
              \ifnum\j=1\relax
                \node[cell, fill=teal!13] at ({0.26 + \j*0.78}, {-\i*0.56}) {$\mat{Z}_{0,1}$};
              \else
                \node[cell, fill=white, text=black!60] at ({0.26 + \j*0.78}, {-\i*0.56}) {$0$};
              \fi
            \fi
          \else
            \pgfmathtruncatemacro{\dist}{abs(\i-\j)}
            \ifnum\dist<2\relax
              \node[cell, fill=teal!13] at ({0.26 + \j*0.78}, {-\i*0.56}) {$\mat{Z}_{\i,\j}$};
            \else
              \node[cell, fill=white, text=black!60] at ({0.26 + \j*0.78}, {-\i*0.56}) {$0$};
            \fi
          \fi
        }
      }
    \end{scope}

    \begin{scope}[xshift=8.30cm]
      \node[anchor=south] at (1.82, 0.42) {$\Delta\mat{A} = \mat{Z}_L\mat{A} - \mat{A}\mat{Z}_L$};
      \node[anchor=south west, inner sep=0.5pt, font=\scriptsize] at (-0.05, 0.08) {$n'$};
      \node[anchor=north east, inner sep=0.5pt, font=\scriptsize] at (-0.05, 0.06) {$n$};
      \draw[black!55, line width=0.35pt] (-0.28, 0.28) -- (0.20, -0.04);
      \foreach \j in {0,1,2,3} {
        \node[font=\scriptsize] at ({0.26 + \j*0.78 + 0.39}, 0.16) {$\j$};
      }
      \foreach \i in {0,1,2,3} {
        \node[font=\scriptsize] at (0.06, {-\i*0.56 - 0.28}) {$\i$};
        \foreach \j in {0,1,2,3} {
          \pgfmathtruncatemacro{\isbd}{(\i==3 || \j==3) ? 1 : 0}
          \ifnum\isbd=1\relax
            \node[cell, fill=orange!20] at ({0.26 + \j*0.78}, {-\i*0.56}) {$*$};
          \else
            \node[cell, fill=white, text=black!60] at ({0.26 + \j*0.78}, {-\i*0.56}) {$0$};
          \fi
        }
      }
    \end{scope}
  \end{tikzpicture}
  \caption{Block structure for $L=3$, where the dimensions of degrees $0,1,2,3$ are $1,9,15,21$, respectively. Asterisks ($*$) denote possibly nonzero blocks.}
  \label{fig:cfr-block-structure}
\end{figure}

Taking the blocks $\mat{A}_{n,n'}$ and $\mat{Z}_{n,n'}$ of $\mat{A}$ and $\mat{Z}_L$ and summing over the intermediate degree $l$ give
\begin{equation}\label{eq:app-cfr-da-sum}
  (\Delta\mat{A})_{n,n'} = \sum_{l=0}^{L}\bigl(\mat{Z}_{n,l}\mat{A}_{l,n'} - \mat{A}_{n,l}\mat{Z}_{l,n'}\bigr).
\end{equation}
Arrange the vector spherical harmonics of degree $n$ columnwise into $\mat{Y}_n$.
Without truncation, $\cos\theta$ is a scalar and commutes with the material tensor in Eq.~\eqref{eq:cfr-ab}.
By completeness of the vector spherical harmonics, the corresponding infinite matrices $\mat{Z}$ and $\mat{A}$ also commute, giving
\begin{equation}\label{eq:app-cfr-inf-comm}
  \sum_{l=0}^{\infty}\mat{Z}_{n,l}\mat{A}_{l,n'}
  = \sum_{l=0}^{\infty}\mat{A}_{n,l}\mat{Z}_{l,n'}
  = \int_{\Sbb^2}\mat{Y}_n^{\dagger}\cos\theta\,\bigl(\mat{I}-\mathcal{P}+\varepsilon^{-1}\mathcal{P}\bigr)\mat{Y}_{n'}\,\dd\Omega.
\end{equation}
Splitting both sums after degree $L$ gives
\begin{equation}\label{eq:app-cfr-split-sum}
  \sum_{l=0}^{L}\mat{Z}_{n,l}\mat{A}_{l,n'} + \sum_{l=L+1}^{\infty}\mat{Z}_{n,l}\mat{A}_{l,n'}
  = \sum_{l=0}^{L}\mat{A}_{n,l}\mat{Z}_{l,n'} + \sum_{l=L+1}^{\infty}\mat{A}_{n,l}\mat{Z}_{l,n'}.
\end{equation}
By the block tridiagonal structure, $\mat{Z}_{n,l}=\mat{Z}_{l,n'}=\mat{0}$ whenever $n,n'\le L$ and $l\ge L+2$.
Rearranging terms yields
\begin{equation}\label{eq:app-cfr-da-tail}
  \begin{aligned}
    (\Delta\mat{A})_{n,n'}
    &= \sum_{l=L+1}^{\infty}\bigl(\mat{A}_{n,l}\mat{Z}_{l,n'} - \mat{Z}_{n,l}\mat{A}_{l,n'}\bigr) \\
    &= \mat{A}_{n,L+1}\mat{Z}_{L+1,n'} - \mat{Z}_{n,L+1}\mat{A}_{L+1,n'}.
  \end{aligned}
\end{equation}
In the last line of Eq.~\eqref{eq:app-cfr-da-tail}, the first term can be nonzero only when $n'=L$, and the second term only when $n=L$.
Therefore, only the rows and columns of degree $L$ in $\Delta\mat{A}$ can be nonzero (Fig.~\ref{fig:cfr-block-structure}).
For example, when $L=3$, $(\Delta\mat{A})_{2,1}=\mat{0}$, whereas $(\Delta\mat{A})_{3,1}=-\mat{Z}_{3,4}\mat{A}_{4,1}$.

In actual computation, the block tridiagonal structure of $\mat{Z}_L$ allows the degree $L$ columns to be computed directly from Eq.~\eqref{eq:app-cfr-da-sum} as
\begin{equation}\label{eq:app-cfr-da-col}
  (\Delta\mat{A})_{n,L} = \sum_{l=0}^{L}\mat{Z}_{n,l}\mat{A}_{l,L} - \mat{A}_{n,L-1}\mat{Z}_{L-1,L} - \mat{A}_{n,L}\mat{Z}_{L,L}.
\end{equation}
This requires only the degree $L-1$ and degree $L$ columns of $\mat{A}$.
The degree $L$ rows follow analogously, and no matrix entries of degree $L+1$ need to be assembled.
The same holds for $\mat{B}$.
From $\mat{R}_r\mat{Z}_L=\mat{Z}_L\mat{R}_r$ and Eq.~\eqref{eq:app-cfr-uk},
\begin{equation}\label{eq:app-cfr-dk}
  \Delta\mat{K} = \Delta\mat{A} + \mat{R}_r(\Delta\mat{B}-\Delta\mat{A}),
\end{equation}
so only the rows and columns of degree $L$ in $\Delta\mat{K}$ can be nonzero as well.
By rank subadditivity, $\operatorname{rank}(\Delta\mat{K})\le 6(2L+1)$.

By Eq.~\eqref{eq:app-cfr-delta}, $\Delta(\Umat\mat{K})=(\Delta\Umat)\mat{K}+\Umat(\Delta\mat{K})$.
Eliminating $\Umat$ using Eq.~\eqref{eq:app-cfr-uk} yields
\begin{equation}\label{eq:app-cfr-du}
  \Delta\Umat = (k_0 r)^2\bigl[\Delta(\mat{B}-\mat{A}) - (\mat{B}-\mat{A})\mat{K}^{-1}(\Delta\mat{K})\bigr]\mat{K}^{-1}.
\end{equation}
The matrix $\Delta\Umat$ is generally dense.
Take $\mat{M}=\mat{B}-\mat{A}$ or $\mat{K}$, and partition the rows and columns of $\Delta\mat{M}$ into two groups corresponding to degrees $0$ through $L-1$ and degree $L$. Denote the block formed by row group $i$ and column group $j$ by $\mat{M}^{ij}$.
By Eq.~\eqref{eq:app-cfr-da-tail},
\begin{equation}\label{eq:app-cfr-dm-fac}
  \Delta\mat{M}
  = \begin{pmatrix} \mat{0} & \mat{M}^{12} \\ \mat{M}^{21} & \mat{M}^{22} \end{pmatrix}
  = \underbrace{\begin{pmatrix} \mat{M}^{12} & \mat{0} \\ \mat{M}^{22} & \mat{I} \end{pmatrix}}_{\mat{G}_{\mat{M}}}
    \underbrace{\begin{pmatrix} \mat{0} & \mat{I} \\ \mat{M}^{21} & \mat{0} \end{pmatrix}}_{\mat{F}_{\mat{M}}}.
\end{equation}
From the dimension of degree $L$, both block columns of $\mat{G}_{\mat{M}}$ have $3(2L+1)$ columns, and both block rows of $\mat{F}_{\mat{M}}$ have $3(2L+1)$ rows.
Hence, the dimensions of $\mat{G}_{\mat{M}}$ and $\mat{F}_{\mat{M}}$ are $(3N_m+1)\times 6(2L+1)$ and $6(2L+1)\times(3N_m+1)$, respectively.

Substituting Eq.~\eqref{eq:app-cfr-dm-fac} into Eq.~\eqref{eq:app-cfr-du}, multiplying the rightmost $\mat{K}^{-1}$ into the right factor of each term, and marking the three solved factors with tildes give
\begin{equation}\label{eq:app-cfr-du-fac}
  \Delta\Umat = (k_0 r)^2\Bigl\{
    \mat{G}_{\mat{B}-\mat{A}}\underbrace{(\mat{F}_{\mat{B}-\mat{A}}\mat{K}^{-1})}_{\widetilde{\mat{F}}_{\mat{B}-\mat{A}}}
    - (\mat{B}-\mat{A})\underbrace{(\mat{K}^{-1}\mat{G}_{\mat{K}})}_{\widetilde{\mat{G}}_{\mat{K}}}
      \underbrace{(\mat{F}_{\mat{K}}\mat{K}^{-1})}_{\widetilde{\mat{F}}_{\mat{K}}}
  \Bigr\}.
\end{equation}
For the left multiplication, the system is solved with $\mat{G}_{\mat{K}}$ as the right hand side.
For the two right multiplications, the transposed system is solved with $\mat{F}_{\mat{B}-\mat{A}}^{\trans}$ and $\mat{F}_{\mat{K}}^{\trans}$ as right hand sides, and the solutions are transposed back.
Each of the three solves involves $6(2L+1)$ right hand sides.

Using $\mat{I}_{:,L}$ as the right hand side, Eq.~\eqref{eq:app-cfr-uk} gives the starting columns of the recurrence,
\begin{equation}\label{eq:app-cfr-ul-col}
  \mat{K}(\mat{K}^{-1})_{:,L} = \mat{I}_{:,L}, \qquad
  \Umat_{:,L} = (k_0 r)^2(\mat{B}-\mat{A})(\mat{K}^{-1})_{:,L}.
\end{equation}
For fixed $m$ and $s$, extract the single column corresponding to $(m,s)$ from the degree $n$ columns of $\Umat$ and $\Delta\Umat$, and denote them by $\Umat_n$ and $(\Delta\Umat)_n$, respectively.
By Eq.~\eqref{eq:app-cfr-costheta} and the orthonormality of spherical harmonics, only the entries of degrees $n-1$, $n$, and $n+1$ within the same $(m,s)$ group can be nonzero in that column of $\mat{Z}_L$.
Hence, for $n>\max(\abs{m},\abs{s})$, the column $(\Umat\mat{Z}_L)_n$ is a linear combination of these three columns of $\Umat$,
\begin{equation}\label{eq:app-cfr-uzl}
  (\Umat\mat{Z}_L)_n = a_n\Umat_{n-1} - \frac{ms}{n(n+1)}\Umat_n + a_{n+1}\Umat_{n+1}.
\end{equation}
Set $\Umat_{L+1}=\mat{0}$ at $n=L$.
Left multiplication by $\mat{Z}_L$ uses only $\Umat_n$.
Equation~\eqref{eq:app-cfr-delta} then gives
\begin{equation}\label{eq:app-cfr-du-col}
  (\Delta\Umat)_n = \mat{Z}_L\Umat_n - (\Umat\mat{Z}_L)_n.
\end{equation}
Substituting the expansion of $(\Umat\mat{Z}_L)_n$ and solving for $\Umat_{n-1}$ yield
\begin{equation}\label{eq:app-cfr-rec}
  \Umat_{n-1} = \frac{1}{a_n}\Bigl[\Bigl(\mat{Z}_L + \frac{ms}{n(n+1)}\mat{I}\Bigr)\Umat_n - a_{n+1}\Umat_{n+1} - (\Delta\Umat)_n\Bigr].
\end{equation}
In Eq.~\eqref{eq:app-cfr-rec}, $n$ decreases from $L$ to $\max(\abs{m},\abs{s})+1$, where $a_n>0$.
When $L>\max(\abs{m},\abs{s})$, the first step is
\begin{equation}\label{eq:app-cfr-rec-init}
  \Umat_{L-1} = \frac{1}{a_L}\Bigl[\Bigl(\mat{Z}_L + \frac{ms}{L(L+1)}\mat{I}\Bigr)\Umat_L - (\Delta\Umat)_L\Bigr].
\end{equation}
Recursing downward over every group $(m,s)$ recovers the full matrix $\Umat$.
In the same way, the remaining entries of $\mat{A}$ and $\mat{B}$ can be recovered from their own last two degree rows and columns.

\textbf{Elimination of $\mat{K}$.}
The matrix $\mat{Z}_L$ is orthogonally diagonalized separately within each $(m,s)$ group.
In this basis, the factorization of $\Delta\mat{K}$ in Eq.~\eqref{eq:app-cfr-dm-fac} takes the form of Eq.~(2.1) in Ref.~\cite{gohberg1995}.
This paper uses Algorithm~2.1 of that reference, namely fast Gaussian elimination with partial pivoting (fast GEPP), to factor $\mat{K}$ in the transformed basis.
When the eigenvalues corresponding to a row and column coincide, the entry is extracted directly from the transformed $\mat{K}$, stored separately, and updated during elimination \cite{poloni2010}.
Because the off diagonal entries of each tridiagonal block are all nonzero, the eigenvalues within each group are distinct, so each row has at most $3(2L+1)$ such entries.
Since $\mat{K}$ has dimension $O(L^2)$ and $\mat{G}_{\mat{K}}$ in Eq.~\eqref{eq:app-cfr-dm-fac} has $O(L)$ columns, the factorization still requires $O(L^5)$ operations including these updates.

After factorization, each right hand side requires one forward substitution and one backward substitution of dimension $3N_m+1$, each costing $O(L^4)$ operations.
The three solves for $\Delta\Umat$ have $6(2L+1)$ right hand sides each, and Eq.~\eqref{eq:app-cfr-ul-col} has $3(2L+1)$ right hand sides.
Computing the degree $L$ rows adds another $3(2L+1)$ right hand sides.
There are only $O(L)$ right hand sides in total, so all triangular substitutions together cost $O(L^5)$ operations.
Once the spectral coefficients are given, including basis transformations, solves, and column by column recurrence, constructing the full $\Umat$ requires $O(L^5)$ operations and $O(L^4)$ memory.

\textbf{Algorithmic steps.}
All calls to $\operatorname{solve}$ in Algorithm~\ref{alg:cfr-elim} share a single fast GEPP factorization and include the forward and inverse basis transformations.
If only radial propagation is needed, it suffices to return the two factors of $\Delta\Umat$ together with the degree $L$ rows and columns of $\Umat$, without forming $\Delta\Umat$ or recursing for the remaining columns.

\begin{algorithm}[!htbp]
  \caption{CFR material elimination and construction of $\Umat$.}
  \label{alg:cfr-elim}
  \small
  \begin{algorithmic}[1]
    \Require $L$, $k_0 r$, and $\mat{A}, \mat{B}, \mat{R}_r$ in the circular polarization basis
    \Ensure Full matrix $\Umat$, or factors $\mat{G}_{\Umat}, \mat{F}_{\Umat}, \Umat_{:,L}, \Umat_{L,:}$ for Algorithm~\ref{alg:cfr-rk4}
    \State Construct $\mat{K}$ and $\mat{Z}_L$ from Eqs.~\eqref{eq:app-cfr-uk} and~\eqref{eq:app-cfr-costheta}
    \State Use Eq.~\eqref{eq:app-cfr-delta} to compute only the degree $L$ rows and columns of $\Delta(\mat{B}-\mat{A})$ and $\Delta\mat{K}$
    \State Construct $\mat{G}_{\mat{B}-\mat{A}}, \mat{F}_{\mat{B}-\mat{A}}$ and $\mat{G}_{\mat{K}}, \mat{F}_{\mat{K}}$ by Eq.~\eqref{eq:app-cfr-dm-fac}, and factor the transformed $\mat{K}$ using fast GEPP
    \State $\widetilde{\mat{F}}_{\mat{B}-\mat{A}} \leftarrow \operatorname{solve}(\mat{K}^{\trans},\,\mat{F}_{\mat{B}-\mat{A}}^{\trans})^{\trans}$
    \State $\widetilde{\mat{G}}_{\mat{K}} \leftarrow \operatorname{solve}(\mat{K},\,\mat{G}_{\mat{K}})$
    \State $\widetilde{\mat{F}}_{\mat{K}} \leftarrow \operatorname{solve}(\mat{K}^{\trans},\,\mat{F}_{\mat{K}}^{\trans})^{\trans}$
    \State Stack the left factors of Eq.~\eqref{eq:app-cfr-du-fac} horizontally into $\mat{G}_{\Umat}$ and the right factors vertically into $\mat{F}_{\Umat}$ \Comment{Eq.~\eqref{eq:app-cfr-gufu}}
    \State $\Umat_{:,L} \leftarrow (k_0 r)^2(\mat{B}-\mat{A})\operatorname{solve}(\mat{K},\,\mat{I}_{:,L})$ \Comment{Eq.~\eqref{eq:app-cfr-ul-col}}
    \If{only radial propagation is needed}
      \State $\Umat_{L,:} \leftarrow (k_0 r)^2\operatorname{solve}\bigl(\mat{K}^{\trans},\,[(\mat{B}-\mat{A})_{L,:}]^{\trans}\bigr)^{\trans}$ \Comment{Eq.~\eqref{eq:app-cfr-ul-row}}
      \State \Return $\mat{G}_{\Umat},\,\mat{F}_{\Umat},\,\Umat_{:,L},\,\Umat_{L,:}$
    \EndIf
    \State $\Delta\Umat \leftarrow \mat{G}_{\Umat}\mat{F}_{\Umat}$
    \For{each group $(m,s)$}
      \State Extract $\Umat_L$ from $\Umat_{:,L}$ and set $\Umat_{L+1}\leftarrow\mat{0}$
      \For{$n$ from $L$ down to $\max(\abs{m},\abs{s})+1$}
        \State Compute $\Umat_{n-1}$ from $\Umat_n$, $\Umat_{n+1}$, and $(\Delta\Umat)_n$ using Eq.~\eqref{eq:app-cfr-rec}
      \EndFor
    \EndFor
    \State \Return $\Umat$
  \end{algorithmic}
\end{algorithm}

\subsection{\texorpdfstring{$O(L^5)$}{O(L^5)} algorithm for radial propagation}\label{app:cfr-rk4}
By Eq.~\eqref{eq:lifted-xy}, radial integration propagates $\mat{X}$ and $\mat{Y}$ directly,
\begin{equation}\label{eq:app-cfr-ode}
  \begin{aligned}
    \frac{\dd\mat{X}}{\dd r} &= -\ii k_0\mat{H}^{\trans}\Umat(\mat{J}\mat{X}+\mat{H}\mat{Y}), \\
    \frac{\dd\mat{Y}}{\dd r} &= \ii k_0\mat{J}^{\trans}\Umat(\mat{J}\mat{X}+\mat{H}\mat{Y}),
  \end{aligned}
  \qquad \Tmat = \mat{Y}\mat{X}^{-1}.
\end{equation}
The standard algorithm has two $O(L^6)$ steps, namely evaluating $\Umat(\mat{J}\mat{X}+\mat{H}\mat{Y})$ at each RK4 stage and recovering $\Tmat$ from $\mat{X}$ and $\mat{Y}$ at the end of each step.
Forming $\mat{J}\mat{X}+\mat{H}\mat{Y}$ requires only $O(L^4)$ operations.
The left multiplication by $\Umat$ is considered first.

\textbf{From spherical harmonic coefficients to the $\theta$ grid.}
Following a pseudospectral approach, the azimuthal order $m$ is kept fixed while the spherical harmonic coefficients are inverse transformed onto a $\theta$ grid that is free of aliasing for truncation order $L$. After performing the operations across the $\theta$ nodes, the result is transformed back to the spherical harmonic domain.
Take any column of $\mat{J}\mat{X}+\mat{H}\mat{Y}$, transform it to the circular polarization basis using $\mat{C}$, pad the degree $0$ component with zero, and denote the resulting vector by $\vect{v}$.
Define the spin-weighted inverse Legendre transform as
\begin{subequations}
  \begin{equation}\label{eq:app-cfr-leg-def}
    \begin{aligned}
      [\mat{L}(\theta)\vect{v}]_{ms} &= \sum_{n=\max(\abs{m},\abs{s})}^{L} {}_{s}Y_{mn}(\theta,0)\,v_{mns}, \\
      -L\le m\le L,&\qquad s=+1,-1,0.
    \end{aligned}
  \end{equation}
  Each row of $\mat{L}(\theta)$ involves only spherical harmonic coefficients with the same $m$ and $s$.
  For fixed $m$, arrange the three columns of each degree $n\ge 1$ in the order $s=+1,-1,0$.
  With $n_0=\max(1,\abs{m})$ and suppressing the argument $(\theta,0)$ of the spherical harmonics,
  \begin{equation}\label{eq:app-cfr-leg-mat}
    \setlength{\arraycolsep}{2.0pt}
    \mat{L}(\theta)\big\vert_{m,\,n\ge 1} =
    \begin{pmatrix}
      {}_{+1}Y_{m,n_0} & 0 & 0 & \cdots & {}_{+1}Y_{mL} & 0 & 0 \\
      0 & {}_{-1}Y_{m,n_0} & 0 & \cdots & 0 & {}_{-1}Y_{mL} & 0 \\
      0 & 0 & Y_{m,n_0} & \cdots & 0 & 0 & Y_{mL}
    \end{pmatrix}.
  \end{equation}
\end{subequations}
When $m=0$, append the degree $0$ column $(0,0,Y_{00})^{\trans}$ on the far left.
For example, setting $s=+1$ in Eq.~\eqref{eq:app-cfr-costheta} generates all remaining nonzero entries in the first row by upward recurrence from ${}_{+1}Y_{m,n_0}$.

Abbreviate $\mat{L}^{\mathrm{out}}=\mat{L}(\theta^{\mathrm{out}})$ and $\mat{L}^{\mathrm{in}}=\mat{L}(\theta^{\mathrm{in}})$.
The matrix block mapping from the input node $\theta^{\mathrm{in}}$ to the output node $\theta^{\mathrm{out}}$ is
\begin{equation}\label{eq:app-cfr-uhat}
  \begin{aligned}
    \widehat{\Umat}(\theta^{\mathrm{out}},\theta^{\mathrm{in}}) &= \mat{L}^{\mathrm{out}}\Umat(\mat{L}^{\mathrm{in}})^{\dagger}, \\
    [\widehat{\Umat}]_{ms,m's'} &= \sum_{n,n'} {}_{s}Y_{mn}(\theta^{\mathrm{out}},0)\,U_{mn,m'n'}^{ss'}\,{}_{s'}Y_{m'n'}^{*}(\theta^{\mathrm{in}},0).
  \end{aligned}
\end{equation}
where $U_{mn,m'n'}^{ss'}$ denotes the entries of $\Umat$ in the circular polarization basis.
Each $\theta$ node has $3(2L+1)$ components, and there are $O(L)$ nodes on both the input and output sides.
Direct matrix vector multiplication for every pair of $\theta$ nodes would require $O(L^4)$ operations per column.
The interaction between each pair of $\theta$ nodes is reduced below to scalar weighting.

\textbf{Construction of $\mat{G}$ and $\mat{F}$.}
Line~7 of Algorithm~\ref{alg:cfr-elim} writes the two terms in Eq.~\eqref{eq:app-cfr-du-fac} as a single product,
\begin{equation}\label{eq:app-cfr-gufu}
  \begin{aligned}
    \Delta\Umat &= \mat{G}_{\Umat}\mat{F}_{\Umat}, \\
    \mat{G}_{\Umat} &= (k_0 r)^2\bigl(\mat{G}_{\mat{B}-\mat{A}}\ \ -(\mat{B}-\mat{A})\widetilde{\mat{G}}_{\mat{K}}\bigr), \qquad
    \mat{F}_{\Umat} = \begin{pmatrix} \widetilde{\mat{F}}_{\mat{B}-\mat{A}} \\ \widetilde{\mat{F}}_{\mat{K}} \end{pmatrix}.
  \end{aligned}
\end{equation}
When right multiplied by $\mat{Z}_L$, the columns of Eq.~\eqref{eq:app-cfr-leg-mat} combine linearly according to Eq.~\eqref{eq:app-cfr-costheta}.
For $n<L$, the result matches multiplication by $\cos\theta$.
For $n=L$, the degree $L+1$ term is missing.
Expanding the difference, with the degree $L$ columns placed to the right of the vertical bar, gives
\begin{equation}\label{eq:app-cfr-lambda}
  \begin{aligned}
    \cos\theta\,\mat{L}(\theta) - \mat{L}(\theta)\mat{Z}_L
    &= \bigl(\underbrace{\mat{0}}_{n<L}\ \ \underbrace{\bm{\Lambda}(\theta)}_{n=L}\bigr) \\
    &= \left(
    \setlength{\arraycolsep}{2.4pt}
    \begin{array}{ccc|ccccc}
      0 & \cdots & 0 & \Lambda_{-L,+1} & 0 & \cdots & 0 & 0 \\
      0 & \cdots & 0 & 0 & \Lambda_{-L,-1} & \cdots & 0 & 0 \\
      \vdots & \ddots & \vdots & \vdots & \vdots & \ddots & \vdots & \vdots \\
      0 & \cdots & 0 & 0 & 0 & \cdots & \Lambda_{L,-1} & 0 \\
      0 & \cdots & 0 & 0 & 0 & \cdots & 0 & \Lambda_{L,0}
    \end{array}
    \right).
  \end{aligned}
\end{equation}
Both the rows and the degree $L$ columns are ordered by $m=-L,\dots,L$, with $s=+1,-1,0$ for each $m$.
Row $(m,s)$ can be nonzero only in column $(m,L,s)$, where the entry is $\Lambda_{m,s}=a_{L+1}\,{}_{s}Y_{m,L+1}(\theta,0)$.
Apply this identity on the output side of $\widehat{\Umat}$ and its conjugate transpose on the input side.
Using the superscripts $\mathrm{out}$ and $\mathrm{in}$, subtracting the two identities, and invoking $\mat{Z}_L^{\dagger}=\mat{Z}_L$ give
\begin{equation}\label{eq:app-cfr-cauchy-diff}
  \begin{aligned}
    (\cos\theta^{\mathrm{out}}-\cos\theta^{\mathrm{in}})\widehat{\Umat}
    ={}& \mat{L}^{\mathrm{out}}(\mat{Z}_L\Umat-\Umat\mat{Z}_L)(\mat{L}^{\mathrm{in}})^{\dagger} \\
       &+ \bm{\Lambda}^{\mathrm{out}}\Umat_{L,:}(\mat{L}^{\mathrm{in}})^{\dagger}
        - \mat{L}^{\mathrm{out}}\Umat_{:,L}(\bm{\Lambda}^{\mathrm{in}})^{\dagger}.
  \end{aligned}
\end{equation}
Replace $\Delta\Umat$ in the first term by $\mat{G}_{\Umat}\mat{F}_{\Umat}$, while the last two terms use only the degree $L$ rows and columns of $\Umat$.
Arranging the output factors horizontally and the input factors vertically defines
\begin{equation}\label{eq:app-cfr-gf}
  \mat{G}(\theta^{\mathrm{out}}) = \bigl(\mat{L}^{\mathrm{out}}\mat{G}_{\Umat}\ \ \bm{\Lambda}^{\mathrm{out}}\ \ -\mat{L}^{\mathrm{out}}\Umat_{:,L}\bigr), \qquad
  \mat{F}(\theta^{\mathrm{in}}) = \begin{pmatrix} \mat{F}_{\Umat}(\mat{L}^{\mathrm{in}})^{\dagger} \\ \Umat_{L,:}(\mat{L}^{\mathrm{in}})^{\dagger} \\ (\bm{\Lambda}^{\mathrm{in}})^{\dagger} \end{pmatrix}.
\end{equation}
Consequently, whenever $\cos\theta^{\mathrm{out}}\neq\cos\theta^{\mathrm{in}}$,
\begin{equation}\label{eq:app-cfr-cauchy}
  \widehat{\Umat}(\theta^{\mathrm{out}},\theta^{\mathrm{in}}) = \frac{\mat{G}(\theta^{\mathrm{out}})\mat{F}(\theta^{\mathrm{in}})}{\cos\theta^{\mathrm{out}}-\cos\theta^{\mathrm{in}}}.
\end{equation}
The matrix $\mat{G}$ has $3(2L+1)$ rows and $(12+3+3)(2L+1)$ columns across its three blocks, and $\mat{F}$ has transposed dimensions.
After multiplying each block by its cosine difference, the full matrix is the product of the vertically stacked $\mat{G}$ blocks and horizontally stacked $\mat{F}$ blocks. Its rank is at most $18(2L+1)$, which is a Cauchy like structure \cite{pan2000}.
When $\Umat=\mat{I}$, $\Delta\Umat=\mat{0}$, and the scalar case at fixed $m$ reduces to the Christoffel--Darboux formula for spherical harmonic projection \cite{jakobchien1997}.

\textbf{Evaluating $\Umat\vect{v}$ on $\cos\theta$ nodes.}
Choose $\cos\theta_i^{\mathrm{out}}$ and $\cos\theta_j^{\mathrm{in}}$ as the $L+1$ and $L+2$ Gauss--Legendre nodes, respectively, so the two node sets are disjoint.
Index the corresponding $\cos\theta$ nodes by $i$ and $j$, let $w_i^{\mathrm{out}}$ and $w_j^{\mathrm{in}}$ be their quadrature weights, and note that the factor $2\pi$ comes from azimuthal integration.
For fixed $m$ and $s$, the conjugate product of two polar basis functions is a polynomial in $\cos\theta$ of degree at most $2L$, so both grids satisfy exact discrete orthogonality,
\begin{equation}\label{eq:app-cfr-gl-orth}
  \sum_{j} 2\pi w_j^{\mathrm{in}}(\mat{L}_j^{\mathrm{in}})^{\dagger}\mat{L}_j^{\mathrm{in}}
  = \sum_{i} 2\pi w_i^{\mathrm{out}}(\mat{L}_i^{\mathrm{out}})^{\dagger}\mat{L}_i^{\mathrm{out}}
  = \mat{I}.
\end{equation}
Applying the inverse Legendre transform $\widehat{\vect{v}}_j=\mat{L}_j^{\mathrm{in}}\vect{v}$, substituting Eqs.~\eqref{eq:app-cfr-gl-orth} and~\eqref{eq:app-cfr-cauchy}, and pulling $\mat{G}_i$ outside the sum give
\begin{equation}\label{eq:app-cfr-uv}
  \begin{aligned}
    \widehat{\vect{u}}_i = \mat{L}_i^{\mathrm{out}}\Umat\vect{v}
    &= \sum_{j} 2\pi w_j^{\mathrm{in}}\widehat{\Umat}(\theta_i^{\mathrm{out}},\theta_j^{\mathrm{in}})\widehat{\vect{v}}_j
     = \mat{G}_i\sum_{j}\frac{2\pi w_j^{\mathrm{in}}\mat{F}_j\widehat{\vect{v}}_j}{\cos\theta_i^{\mathrm{out}}-\cos\theta_j^{\mathrm{in}}}, \\
    \Umat\vect{v} &= \sum_{i} 2\pi w_i^{\mathrm{out}}(\mat{L}_i^{\mathrm{out}})^{\dagger}\widehat{\vect{u}}_i.
  \end{aligned}
\end{equation}
Each column requires only the following three steps, without ever forming $\mat{G}_i\mat{F}_j$.
\begin{enumerate}
  \item Compute $\mat{F}_j\widehat{\vect{v}}_j$ once at each input $\theta$ node and reuse it for all output $\theta$ nodes.
  \item For each $i$, sum over $j$ using Eq.~\eqref{eq:app-cfr-uv}. Each node pair $(\cos\theta_i^{\mathrm{out}},\cos\theta_j^{\mathrm{in}})$ requires only a weighted accumulation of $18(2L+1)$ entries.
  \item Left multiply by $\mat{G}_i$, forward transform back to the spherical harmonic domain, drop degree $0$, and transform back to the original basis with $\mat{C}^{\dagger}$.
\end{enumerate}
Steps~(1) and~(3) cost $O(L^2)$ operations per $\theta$ node, including the Legendre transforms grouped by $(m,s)$.
Step~(2) involves $O(L^2)$ pairs $(\cos\theta_i^{\mathrm{out}},\cos\theta_j^{\mathrm{in}})$, each costing $O(L)$ operations.
Thus, each column costs $O(L^3)$ operations, and all $2N_m$ columns together cost $O(L^5)$ operations.

\textbf{Reusing $\mat{G}_i$ and $\mat{F}_j$ across all columns.}
The degree $L$ columns and rows of $\Umat$ are obtained from Eqs.~\eqref{eq:app-cfr-ul-col} and~\eqref{eq:app-cfr-uk} via
\begin{equation}\label{eq:app-cfr-ul-row}
  \Umat_{:,L} = (k_0 r)^2(\mat{B}-\mat{A})(\mat{K}^{-1})_{:,L}, \qquad
  \Umat_{L,:}\mat{K} = (k_0 r)^2(\mat{B}-\mat{A})_{L,:}.
\end{equation}
Both equations share the factorization from Algorithm~\ref{alg:cfr-elim}.
Applying Legendre transforms to these rows, columns, and the factors $\mat{G}_{\Umat},\mat{F}_{\Umat}$ builds the factors at all $\theta$ nodes in only $O(L^4)$ operations and $O(L^3)$ memory, without recursing for the remaining columns of $\Umat$.

\textbf{Rotating normalization of the rows of $\mat{X}$.}
When traditional IITM performs RK4 propagation via Eq.~\eqref{eq:lifted-xy}, it solves $\Tmat\mat{X}=\mat{Y}$ at the end of every step and restarts the next step with $\mat{X}=\mat{I}$ and $\mat{Y}=\Tmat$.
However, right multiplying both $\mat{X}$ and $\mat{Y}$ by any invertible matrix leaves $\mat{Y}\mat{X}^{-1}$ unchanged.
By Eq.~\eqref{eq:app-cfr-ode}, every RK4 stage slope is right multiplied by the same matrix.
Consequently, the fast algorithm reduces only a subset of rows of $\mat{X}$ to the corresponding rows of the identity matrix at each step, and solves the full system $\Tmat\mat{X}=\mat{Y}$ only once at the outer boundary.
This reduces the cost of normalization and recovery from $O(N_r L^6)$ to $O(N_r L^5 + L^6)$.

The angular degrees from $L$ down to $1$ are partitioned into groups and processed cyclically, one group per step.
In the test cases of Table~\ref{tab:exp019-fast}, each group contains at most four degrees, including all orders $m$ and both polarizations of those degrees.
Subscripts $1$ and $2$ denote the selected indices and the remaining indices, respectively.
Blocking in this order and applying the same column transformation to both $\mat{X}$ and $\mat{Y}$ yield
\begin{equation}\label{eq:app-cfr-rot-xy}
  \begin{aligned}
    \mat{X}' &= \mat{X}\begin{pmatrix} \mat{X}_{11}^{-1} & -\mat{X}_{11}^{-1}\mat{X}_{12} \\ \mat{0} & \mat{I} \end{pmatrix}
              = \begin{pmatrix} \mat{I} & \mat{0} \\ \mat{X}_{21}\mat{X}_{11}^{-1} & \mat{X}_{22}-\mat{X}_{21}\mat{X}_{11}^{-1}\mat{X}_{12} \end{pmatrix}, \\
    \mat{Y}' &= \mat{Y}\begin{pmatrix} \mat{X}_{11}^{-1} & -\mat{X}_{11}^{-1}\mat{X}_{12} \\ \mat{0} & \mat{I} \end{pmatrix}
              = \begin{pmatrix} \mat{Y}_{11}\mat{X}_{11}^{-1} & \mat{Y}_{12}-\mat{Y}_{11}\mat{X}_{11}^{-1}\mat{X}_{12} \\ \mat{Y}_{21}\mat{X}_{11}^{-1} & \mat{Y}_{22}-\mat{Y}_{21}\mat{X}_{11}^{-1}\mat{X}_{12} \end{pmatrix}.
  \end{aligned}
\end{equation}
The relation $\mat{Y}'=\Tmat\mat{X}'$ still holds.
In computation, taking $\mat{X}_{11}$ as the pivot block, the same block Gaussian elimination is applied to $\mat{M}=\mat{X},\mat{Y}$,
\begin{equation}\label{eq:app-cfr-rot-elim}
  \mat{M}'_{:,1}\mat{X}_{11} = \mat{M}_{:,1}, \qquad
  \mat{M}'_{:,2} = \mat{M}_{:,2} - \mat{M}'_{:,1}\mat{X}_{12}.
\end{equation}
Because $\mat{X}_{11}$ has dimension $O(L)$, solving the first equation costs $O(L^4)$ operations.
The second equation updates $O(L^4)$ entries at $O(L)$ operations each, so each step costs $O(L^5)$ operations.
After rescaling the corresponding columns of both matrices simultaneously, all incident columns continue to be propagated.

The common right factor cancels when solving $\Tmat\mat{X}=\mat{Y}$ at the outer boundary, so under identical discretization both algorithms produce the same final $\Tmat$ in exact arithmetic.
Once the spectral coefficients are given, the total matrix operation count is $O(N_r L^5 + L^6)$ and the memory cost is $O(L^4)$.

\textbf{Algorithmic steps.}
Algorithm~\ref{alg:cfr-rk4} starts each step from the current $\mat{X}$ and $\mat{Y}$, retaining only the $\theta$ node factors needed for that step.
The two intermediate RK4 stages share the same factors while evaluating separate slopes.

\begin{algorithm}[H]
  \caption{RK4 radial propagation using $\theta$ grid material evaluation and rotating elimination.}
  \label{alg:cfr-rk4}
  \small
  \begin{algorithmic}[1]
    \Require $L$, $k_0$, radial grid $\{R_p\}_{p=0}^{N_r}$, $\Tmat(R_0)$, and $\mat{G}_{\Umat}, \mat{F}_{\Umat}, \Umat_{:,L}, \Umat_{L,:}$ returned by Algorithm~\ref{alg:cfr-elim} at each sample radius
    \Ensure $\Tmat(R_{N_r})$
    \State $\mat{X}\leftarrow\mat{I}$, $\mat{Y}\leftarrow\Tmat(R_0)$, and partition the angular degrees from $L$ down to $1$ into groups
    \For{$p=1,\dots,N_r$}
      \State Construct $\mat{G}_i$ and $\mat{F}_j$ at the two endpoints and the midpoint using Eq.~\eqref{eq:app-cfr-gf}, reusing shared endpoint factors
      \For{RK4 stage $1$ to $4$}
        \State Take the stage radius and $\mat{X}, \mat{Y}$ from~\ref{app:rk4-step}, and form $\mat{J}\mat{X}+\mat{H}\mat{Y}$
        \State Transform each column to the circular polarization basis, pad degree $0$, apply the inverse Legendre transform, and compute $\mat{F}_j\widehat{\vect{v}}_j$
        \State Perform the weighted sum over $j$ by Eq.~\eqref{eq:app-cfr-uv}, left multiply by $\mat{G}_i$, and forward transform back to the spherical harmonic domain
        \State Drop degree $0$, transform back to the original basis, and compute the two stage slopes by Eq.~\eqref{eq:app-cfr-ode}
      \EndFor
      \State Combine the four stage slopes with weights $1,2,2,1$, scale by $(R_p-R_{p-1})/6$, and add to the initial values of the step
      \State Select the next degree group, apply Eq.~\eqref{eq:app-cfr-rot-elim} to $\mat{X}$ and $\mat{Y}$ simultaneously, and rescale the corresponding columns together
    \EndFor
    \State Solve $\Tmat\mat{X}=\mat{Y}$ and \Return $\Tmat$
  \end{algorithmic}
\end{algorithm}

\begin{remark*}
  When Algorithms~\ref{alg:cfr-elim} and~\ref{alg:cfr-rk4} are used together, the full matrix $\Umat$ does not need to be constructed.
  Line~11 of Algorithm~\ref{alg:cfr-elim} directly returns the two factors of $\Delta\Umat$ together with the degree $L$ rows and columns of $\Umat$, avoiding both the formation of $\Delta\Umat$ and the column by column recurrence for $\Umat$.
  At each sample radius, the memory needed to represent $\Umat$ decreases from $O(L^4)$ to $O(L^3)$, while the total memory remains $O(L^4)$.
  In addition, the backward recurrence in Eq.~\eqref{eq:app-cfr-rec} may significantly amplify rounding errors in certain cases. Using Algorithms~\ref{alg:cfr-elim} and~\ref{alg:cfr-rk4} together bypasses this recurrence directly and thus avoids this numerical stability issue.
\end{remark*}

\section*{Code availability}
The Lean~4 formalization code for Theorems~\ref{thm:cfr}--\ref{thm:std-iitm} is archived on Zenodo \cite{weng_2026_25150141} (\url{https://doi.org/10.5281/zenodo.25150141}).

\section*{Acknowledgements}
This work was supported by the National Natural Science Foundation of China under Grant 62495032 and Grant 62671172.
The computations in this research were performed using the CFFF platform of Fudan University.

\section*{Declaration of generative AI and AI-assisted technologies in the manuscript preparation process}
During the preparation of this work, the authors used OpenAI Codex and GPT-6.2 series models to assist with code writing and formal verification, and Google Gemini~4 series models for language polishing and readability improvement.
After using these tools, the authors reviewed and edited the content as needed and take full responsibility for the content of the published article.

\bibliographystyle{elsarticle-num}
\bibliography{references}

\end{document}